\documentclass[11pt,letterpaper]{article}

\usepackage[margin=1in]{geometry}
\usepackage[T1]{fontenc}
\usepackage[utf8]{inputenc}
\usepackage{lmodern}
\usepackage{amsmath,amssymb,amsthm,mathtools}
\usepackage{microtype}
\usepackage{xcolor}
\usepackage{enumitem}
\usepackage{booktabs}
\usepackage{aliascnt}
\usepackage{url}
\usepackage[hidelinks,pdfencoding=auto,psdextra]{hyperref}
\usepackage[capitalize,noabbrev,nameinlink]{cleveref}

\newtheorem{theorem}{Theorem}[section]
\newcommand{\repeatedtheoremname}{}
\newtheorem*{repeatedtheoreminner}{\repeatedtheoremname}
\newenvironment{repeatedtheorem}[2]
  {\renewcommand{\repeatedtheoremname}{Theorem~\ref{#1}}%
   \begin{repeatedtheoreminner}[#2]}
  {\end{repeatedtheoreminner}}
\newaliascnt{lemma}{theorem}
\newtheorem{lemma}[lemma]{Lemma}
\aliascntresetthe{lemma}
\newaliascnt{corollary}{theorem}
\newtheorem{corollary}[corollary]{Corollary}
\aliascntresetthe{corollary}
\newaliascnt{proposition}{theorem}
\newtheorem{proposition}[proposition]{Proposition}
\aliascntresetthe{proposition}
\theoremstyle{definition}
\newaliascnt{definition}{theorem}

\aliascntresetthe{definition}
\newaliascnt{example}{theorem}

\aliascntresetthe{example}
\theoremstyle{remark}
\newaliascnt{remark}{theorem}
\newtheorem{remark}[remark]{Remark}
\aliascntresetthe{remark}
\crefname{lemma}{Lemma}{Lemmas}
\crefname{corollary}{Corollary}{Corollaries}
\crefname{proposition}{Proposition}{Propositions}
\crefname{definition}{Definition}{Definitions}
\crefname{example}{Example}{Examples}
\crefname{remark}{Remark}{Remarks}
\numberwithin{equation}{section}

\newcommand{\OPT}{\mathrm{OPT}}

\newcommand{\proofparagraph}[1]{\par\smallskip\noindent\textbf{#1}\enspace\ignorespaces}

\newcommand{\Paths}{\mathcal P}

\DeclareMathOperator{\val}{val}
\DeclareMathOperator{\pathend}{end}
\DeclareMathOperator{\Ch}{ch}
\DeclareMathOperator{\Desc}{Desc}
\DeclareMathOperator{\Reach}{Reach}
\DeclareMathOperator{\lcp}{lcp}
\newcommand{\E}{\mathbb E}

\newcommand{\ind}{\mathbf 1}

\newcommand{\papertitle}{Constant-Factor Approximation for Generalized \\ Max--Min Degree Arborescence \\ in Quasi-Polynomial Time}
\newcommand{\paperauthors}{Wenzheng Li}
\newcommand{\paperaffiliations}{University of Bonn, Germany}
\newcommand{\paperemail}{\texttt{wlii3@uni-bonn.de}}

\renewenvironment{abstract}
  {\begin{center}\bfseries \abstractname\end{center}\begin{quotation}\normalfont\normalsize}
  {\end{quotation}}

\hypersetup{pdfauthor={Wenzheng Li},pdftitle={Constant-Factor Approximation for Generalized Max-Min Degree Arborescence in Quasi-Polynomial Time}}

\begin{document}
\hypersetup{pageanchor=false}
\begin{titlepage}
  \begingroup
  \centering
  \vspace*{0.04in}
  {\LARGE\bfseries \papertitle\par}
  \vspace{0.20in}
  {\large \paperauthors\par}
  \vspace{0.04in}
  {\normalsize \paperaffiliations\par}
  {\normalsize \paperemail\par}
  \endgroup
  \vspace{0.12in}

  \begin{abstract}
We give a constant-factor approximation for max--min degree
arborescence (MMDA) in expected $n^{O(\log n)}$ time, improving
the $(\log\log n)^{O(1)}$-approximation of Bamas and Rohwedder.
In MMDA, a special case of the Santa Claus problem, we seek
vertex-disjoint arborescences rooted at prescribed sources in an
$n$-vertex directed graph. We maximize the minimum out-degree
among selected vertices that are not sinks in the input graph.

In generalized MMDA (GMMDA), edges are weighted and we choose
one root from each block of possible sources. Degree is the total
weight of the selected outgoing edges. We extend the path LP to this setting and
round any feasible degree-$K$ solution to an integral solution of
value at least $K/2^{17}-\delta$, where $\delta$ is the maximum
edge weight. The rounding runs in expected polynomial time in the
size of the relaxation. This yields a constant-factor approximation
in expected $n^{O(\log n)}$ time for unweighted GMMDA and for weighted
GMMDA when $\delta$ is sufficiently small relative to the optimum.

Combining trees from different sources is difficult because deleting
a shared vertex can remove an entire subtree. For a single source and
arbitrary nonnegative path costs, we deterministically construct a tree
of large degree whose cost is at most the discounted fractional cost.
By LP duality, this gives a distribution over trees for each block,
with bounds on the path marginals that decay exponentially with depth.
We use partial resampling for the Lov\'asz Local Lemma to choose the
trees and control the degree lost when pruning them to make them
vertex-disjoint.

The same resampling technique gives a constant-factor approximation
for restricted submodular Santa Claus in expected polynomial time.
  \end{abstract}

  \vfill
  \begingroup
  \small
  \setlength{\parindent}{1.2em}
  \setlength{\parskip}{3pt}
  \noindent\textbf{Disclosure of AI Usage.}\enspace
The author developed all results in Sections~\ref{sec:2}
and~\ref{sec:unweighted-single-source} before using AI for this project.
After the release of GPT-5.6 Pro, the author consulted it about applying
Feige's approach based on the Lov\'asz Local Lemma to restricted
submodular Santa Claus. GPT-5.6 Pro pointed the author to the partial
resampling framework and provided the weighted star selection lemma.
The author then developed the remaining results in Section~\ref{sec:4}
independently. The results in Sections~\ref{sec:5} and~\ref{sec:3}
were developed through extensive interaction with GPT-5.6 Pro and
GPT-6 Pro.

ChatGPT was also used to refine the writing and provide
editorial suggestions. The author independently verified all
mathematical claims and proofs, wrote the paper, and takes full responsibility for
the final content.

After submitting the paper to STOC 2027, the author used GPT-6.3
to polish the exposition for this version. The introduction has
been reorganized and Sections~\ref{sec:5} and~\ref{sec:3} have been
interchanged. The results, proof structure, and technical details
are unchanged.
  \par
  \endgroup
\end{titlepage}

\pagenumbering{arabic}
\hypersetup{pageanchor=true}

\section{Introduction}\label{sec:intro}

The \emph{Santa Claus problem}, also called \emph{max--min fair
allocation}, asks us to distribute indivisible resources among players
so that the least satisfied player receives as much value as possible.
We are given a set $P$ of players, a set $R$ of resources, and a
nonnegative value $v_{ij}$ for each player $i\in P$ and resource $j\in R$.
We seek pairwise disjoint bundles $(A_i)_{i\in P}$ maximizing
\[
  \min_{i\in P}\sum_{j\in A_i}v_{ij}.
\]
Since the early work of Bez\'akov\'a and Dani~\cite{BD05} and
Bansal and Sviridenko~\cite{BS06}, a central question has been
whether Santa Claus admits a constant-factor approximation in
polynomial or even quasipolynomial time.
Throughout the paper, $n$ denotes the total number of players and
resources, or the number of vertices in a graph instance.

A standard relaxation is the \emph{configuration LP}. For a target
$T$, each player fractionally chooses a bundle of value at least
$T$, subject to total fractional use at most one for each resource.
Rounding this LP, Asadpour and Saberi~\cite{AS10} obtained a
$\widetilde O(\sqrt n)$-approximation. For general additive
valuations, the best known guarantees are due to Chakrabarty,
Chuzhoy, and Khanna~\cite{CCK09}. They gave an $n^\varepsilon$-approximation
in polynomial time for each fixed $\varepsilon>0$ and a polylogarithmic
approximation in $n^{O(\log n/\log\log n)}$ time. The known hardness
results only rule out factors below $2$, unless
$\mathrm{P}=\mathrm{NP}$~\cite{BD05}.

\subsection{Our results}\label{sec:main-results}

\paragraph{Max--min degree arborescence.}
Our main result concerns a special case of Santa Claus called
\emph{max--min degree arborescence} (MMDA). Given a directed graph
$G=(V,E)$ and a set $S$ of sources, we seek vertex-disjoint
arborescences, one rooted at each source. We maximize the minimum
number of children of a selected vertex, excluding sinks of $G$.

To see the connection with Santa Claus, consider instances with
values in $\{0,1,\infty\}$ in which the player--resource pairs of
value $\infty$ form a matching~\cite{BCG09,BR23}. Here $\infty$
denotes a value sufficient to meet the target. A source represents
a player without a large resource. Each other nonsink vertex
represents a player together with its own large resource, and a
sink represents a resource alone. An edge $u\to v$ means that the
resource at $v$ has value one to the player at $u$.
If $u$ receives this resource, the player at $v$, when present,
must in turn receive resources from its children. An arborescence
records these successive choices. Even with this simple form of the
valuations, the configuration LP has a polynomially large integrality
gap~\cite[full version, Lemma~4.1]{BCG09}.

\paragraph{The path LP for MMDA.}
Bateni, Charikar, and Guruswami~\cite{BCG09} obtained a polylogarithmic
approximation in quasipolynomial time by rounding the \emph{path LP}.
A path to $v$ records the choices that led us to $v$. The LP specifies
how to continue from each such path while respecting vertex capacities.
Bateni et al.~\cite[full version, Sections~4 and~6]{BCG09} derive
the path constraints from Sherali--Adams by conditioning along
paths. See also Bamas~\cite{Bam25}.

Bamas and Rohwedder~\cite{BR23} combined path-LP rounding with the
Lov\'asz Local Lemma and a pruning argument to obtain a
$(\log\log n)^{O(1)}$-approximation, again in quasipolynomial time.
We improve the approximation ratio to a constant.

\begin{theorem}[MMDA]\label{thm:mmda-intro}
MMDA admits a $2^{19}$-approximation in expected $n^{O(\log n)}$ time.
\end{theorem}

We first construct a distribution over arborescences for each
source and then use partial resampling to resolve intersections
between the chosen trees. The same resampling argument gives several
results for Santa Claus. We describe these next, as they also
motivate our generalization of MMDA.

\paragraph{Restricted Santa Claus.}
In the restricted case, each resource $j$ has a value $v_j$, and
$v_{ij}\in\{0,v_j\}$ for every player $i$. Thus players may want
different resources, but agree on the value of any resource they
both want. Bansal and Sviridenko~\cite{BS06} introduced the
configuration LP and used the Lov\'asz Local Lemma to round it.
Feige~\cite{Fei08} proved a constant integrality gap. Haeupler,
Saha, and Srinivasan~\cite{HSS11} made his argument constructive,
giving a constant-factor approximation in expected polynomial time.

A second approach, due to Asadpour, Feige, and Saberi~\cite{AFS12},
uses Haxell's augmenting-tree argument for hypergraph matching~\cite{Hax95}.
Pol\'a\v{c}ek and Svensson~\cite{PS12} obtained a $(4+\varepsilon)$-approximation
in quasipolynomial time by local search. Annamalai, Kalaitzis, and
Svensson~\cite{AKS15} gave a polynomial-time constant-factor
approximation by this approach. Cheng and Mao~\cite{CM18,CM19}
improved the polynomial-time guarantee to $6+\varepsilon$ and then
to $4+\varepsilon$. The integrality gap of the configuration LP
is known to be smaller than $4$~\cite{JRG18,CMG18,CM19}. Haxell and
Szab\'o~\cite{HS25} obtained a bound of $53/15$ by topological methods.

Relative to a target, a large resource can satisfy a player on
its own, whereas small resources must be combined. The sets of
players matchable to distinct large resources are the independent
sets of a transversal matroid. Thus we can view the remaining task
as allocating small resources to a basis of the dual matroid~\cite{DRZ20}.

Given a feasible configuration-LP solution, a standard clustering
argument~\cite{BS06,BGR21} simplifies this choice at a constant-factor
loss. It gives disjoint blocks of players. Whichever player we choose
from each block, all the other players can be matched to large
resources. It remains to choose one player per block and give the
chosen players pairwise disjoint bundles of small resources.

\paragraph{Weighted star selection.}
Suppose each block independently chooses a player and a bundle
for that player. A bundle may lose resources to many others. When
its loss is too large, we redraw the choice for its block and for
just one conflicting block. Our weighted star selection lemma
(\cref{lem:4.1}) gives a sufficient condition for this procedure
to succeed. It follows from the partial resampling framework of
Harris and Srinivasan~\cite{HS19}.

This gives a short rounding argument for the configuration LP.
Suppose each of $r$ groups fractionally chooses one bundle of weight
at least $T$, with total use at most one for each resource. A
resource's weight may depend on the bundle containing it. If each
weight is at most $\delta$, we can choose one bundle per group and
retain disjoint subsets of weight at least $T/32-\delta$ each
(\cref{lem:configuration-rounding}). The algorithm takes at most
$r$ resampling steps in expectation and runs in expected polynomial
time in the size of the supplied solution.

\paragraph{Large and small resources.}
In general Santa Claus, a resource may be large for one player and
small for another. Consider the intermediate case in which all players
agree on which resources are large, but may value small resources
differently. At target
$T$, a large resource has value $\infty$ to the players who can
receive it and zero to the others. A small resource $j$ has value
$v_{ij}\in[0,\delta]$ to player $i$. Each player needs either a large
resource or small resources of total value at least $T$.

Clustering still applies, since it uses only the large-resource
matching and configuration masses~\cite[full version, Appendix~B.2,
proof of Lemma~23]{BGR21}. Giving resource $j$ weight $v_{ij}$ in
each bundle of player $i$ yields the following consequence of
\cref{lem:configuration-rounding}, proved in \cref{sec:configuration-example}.

\begin{corollary}[Santa Claus with large and small resources]
\label{cor:large-small}
There is an absolute constant $C$ such that, for every feasible target
$T>0$ in the large/small Santa Claus setting above, an algorithm finds
an allocation giving every player either a large resource or small
resources of total value at least $T/C-\delta$ in expected polynomial
time. In particular, this gives a constant-factor approximation when
$\delta$ is sufficiently small relative to the optimum.
\end{corollary}

\paragraph{Restricted submodular Santa Claus.}
The players share a normalized monotone submodular function
$f:2^R\to\mathbb R_{\ge0}$, and each player $i$ can receive resources
from a set $\Gamma_i$. Player $i$ values a bundle $A$ at
$f(A\cap\Gamma_i)$. When $f$ is additive, this is restricted Santa
Claus. Bamas, Garg, and Rohwedder~\cite{BGR21} gave a polynomial-time
$O(\log\log n)$-approximation. Applying our rounding argument to
the weighted configurations supplied by their reduction gives the
following improvement (\cref{sec:configuration-example}).

\begin{theorem}[Restricted submodular Santa Claus]\label{thm:restricted-submodular}
Restricted submodular Santa Claus admits a constant-factor approximation
in expected polynomial time in the value-oracle model.
\end{theorem}

There is no restriction on singleton values.

\paragraph{Generalized max--min degree arborescence.}
We now return to MMDA. The allocation problem after clustering
suggests two extensions. Edge weights allow the value of a resource
to depend on the player, and a choice of root allows us to decide
which player in a block receives small resources.
In \emph{generalized max--min degree arborescence} (GMMDA), the input
is a directed graph with positive edge weights whose possible sources
are partitioned into blocks. We seek vertex-disjoint arborescences
with exactly one root from each block. Sources may occur only as roots.
The degree of a selected vertex is the total weight of its selected
outgoing edges. The objective is to maximize the minimum degree over
selected vertices that are not sinks in the input graph.

Unit weights and singleton blocks recover MMDA. The allocation
problem after clustering is the depth-one case. Each player is a
possible source in the block corresponding to its cluster. An edge
from a player to a small resource has weight equal to that player's
value for it. Choosing a root in each block determines
which players receive small resources. Their vertex-disjoint stars
give them disjoint bundles. Allowing deeper trees brings back the
recursive allocation choices of MMDA.

GMMDA is itself a special case of Santa Claus. For each source block
$B$, add $|B|-1$ resources of value $\infty$, available exclusively
to the players in $B$. These can satisfy all but one player in the
block. The remaining choices have the same representation as in
MMDA, with the edge weights giving the finite resource values.

For this model, our approximation retains a constant fraction of the
optimum, up to an additive loss depending on the largest edge weight.
Let $\OPT$ be the positive finite optimum of an $n$-vertex GMMDA
instance, and let $\delta$ be its maximum edge weight.

\begin{theorem}[GMMDA]\label{thm:graph-approximation}

There is an algorithm that finds a feasible family of degree greater than
$(\OPT-\delta)/2^{18}-\delta$ in expected $n^{O(\log n)}$ time.
\end{theorem}

In particular, the additive loss can be absorbed when the edge
weights are small relative to the optimum.

\begin{corollary}[GMMDA with small edge weights]\label{cor:small-weights}
GMMDA admits a $2^{19}$-approximation in expected $n^{O(\log n)}$ time
when $\delta\le 2^{-20}\OPT$.
\end{corollary}

For unit weights, integrality removes the need for a lower bound
on $\OPT$. The case of singleton blocks gives \cref{thm:mmda-intro}.

\begin{corollary}[Unweighted GMMDA]\label{cor:unweighted}
Unweighted GMMDA admits a $2^{19}$-approximation
in expected $n^{O(\log n)}$ time.
\end{corollary}

Our broader motivation is to obtain a constant-factor approximation
for general Santa Claus in quasipolynomial time. A natural approach
is to distinguish large and small values and then apply a
polylogarithmic number of levels of a suitable LP hierarchy.
For GMMDA, the dependencies we need to keep track of follow paths
in the graph. We next describe the resulting relaxation and show
how our graph guarantees follow from a single rounding theorem.

\subsection{The path LP}
\label{sec:path-relaxations}\label{sec:mmda-path-lp}

Suppose we have chosen a path $p$ from a source to a vertex $u$
and want to construct the tree below $u$. Which children can we
choose, and how should we continue below each of them? The answer
may depend on how we reached $u$. For instance, a vertex already
on $p$ is no longer available. Following Bateni, Charikar, and
Guruswami~\cite{BCG09} and Bamas and Rohwedder~\cite{BR23}, we keep
a variable for each path. The important property of the relaxation
is that we can condition on any path of positive mass and obtain a
feasible fractional solution for the tree still to be constructed.

\subsubsection{Representing an arborescence by paths}
\label{sec:path-formulation}
An arborescence contains a unique path from its root to each of its
vertices. We can recover the arborescence from this collection of
paths by joining each path to its one-edge extensions. The same
representation lets us describe all the trees we might choose.

Let $G=(V,E)$ have possible sources $S$ partitioned into
$B_1,\ldots,B_r$. A \emph{source path} is a simple directed path
starting in $S$ and containing no other source. Let $\Paths$ be a
prefix-closed collection of source paths containing every singleton
$(s)$, usually all such paths of length at most $H$. Write $s(p)$,
$\pathend(p)$, and $|p|$ for the source, endpoint, and length of $p$.
Write $p\preceq q$ if $p$ is a prefix of $q$, and $p\prec q$ if
the prefix is proper.

Joining each $p\in\Paths$ to its one-edge extensions $\Ch(p)$
gives a forest rooted at the singleton paths. We call a rooted
subtree of this forest a \emph{path tree}. Different paths in the
forest may end at the same vertex of $G$. We call a collection of
paths \emph{collision-free} if their endpoints are all distinct.
In particular, a collision-free path tree rooted at $p$ represents
an arborescence rooted at $\pathend(p)$.

An \emph{integral family} is a prefix-closed, collision-free set
$F\subseteq\Paths$ containing exactly one singleton $(s)$ from each
block. Prefix closure makes the selected paths into trees, one per
chosen source. Collision freedom ensures that these trees are
vertex-disjoint in $G$.

\paragraph{Weights and value.}
An extension $q\in\Ch(p)$ has weight $w(p,q)=w_q\in(0,\delta]$.
In GMMDA this is the weight of the last edge of $q$. Our rounding
algorithm also allows it to depend on the whole path.
A path is \emph{terminal} if its endpoint is a sink of $G$. Write
$\mathcal L$ for the terminal paths. A path ending at a nonsink
is \emph{nonterminal} even if it has no extensions in $\Paths$.

In a path forest $F$, write $\Ch_F(p)=\Ch(p)\cap F$ for the selected
children of $p$. Their total weight
$\val_F(p)=\sum_{q\in\Ch_F(p)}w_q$ is the degree at $p$. The value of
the forest is
\begin{equation}\label{eq:path-value}
 \val(F)=\min_{p\in F\setminus\mathcal L}
             \sum_{q\in\Ch(p)\cap F}w(p,q),
\end{equation}
with an empty minimum equal to $+\infty$. Thus a nonterminal leaf
gives the forest value zero. Even with a height cutoff, every leaf
of a positive-value forest must end at a sink. For an integral family with
edge weights, \eqref{eq:path-value} is the graph objective.

\paragraph{Descendants.}
When we construct a tree below $p$, its possible vertices are the
paths extending $p$. We use the following notation for the subtree
rooted at $p$, its strict descendants, and those at distance $h$,
respectively.
\[
 \Paths(p)=\{q:p\preceq q\},\qquad
 \Desc(p)=\{q:p\prec q\},\qquad
 \Desc_h(p)=\{q\in\Desc(p):|q|-|p|=h\}.
\]
As for $\Ch_F(p)$, a subscript or superscript $F$ restricts these
sets to a chosen forest.

\subsubsection{The relaxation}
Fix a target degree $K>0$. Let $x_p$ denote the fractional use
of path $p$, and write $z_s=x_{(s)}$ for the mass of source $s$.
In an integral family, selecting a nonterminal path $p$ commits us
to finding children of total weight at least $K$. In the relaxation,
we require weighted child mass $Kx_p$. We explain below why we can
take equality.

Consider the capacity of a vertex $v$. Since $v$ can occur at most
once in an integral family, we require the total mass of paths
ending at $v$ to be at most one. This is \emph{global packing}.

Now fix a prefix $p$. Among its strict extensions, at most one can
end at $v$, and even that one can be present only if $p$ is present.
We therefore require the total mass reaching $v$ below $p$, summed
over \emph{all} depths, to be at most $x_p$. This is
\emph{conditional packing} at $(p,v)$.

The \emph{degree-$K$ path LP} is
\begin{subequations}\label{eq:general-path-lp}
\begin{alignat}{3}
 &\text{Source selection}&
 \sum_{s\in B_i}x_{(s)}&=1
 &\qquad &(i=1,\ldots,r),\label{eq:general-roots}\\
 &\text{Degree}&
 \sum_{q\in\Ch(p)}w(p,q)x_q&=Kx_p
 &&(p\in\Paths\setminus\mathcal L),\label{eq:general-degree}\\
 &\text{Conditional packing}\qquad&
 \sum_{\substack{q:p\prec q\\\pathend(q)=v}}x_q&\le x_p
 &&(p\in\Paths,\ v\in V),\label{eq:general-conditional}\\
 &\text{Global packing}&
 \sum_{p:\pathend(p)=v}x_p&\le1
 &&(v\in V\setminus S),\label{eq:general-global}\\
 &\text{Nonnegativity}&
 x_p&\ge0 &&(p\in\Paths).\label{eq:general-nonnegative}
\end{alignat}
\end{subequations}
For a single prescribed source, conditional packing at the root
already implies global packing. With several sources, we also need
\eqref{eq:general-global} to limit their combined use of a vertex.
By \eqref{eq:general-roots}, the source masses $z_s$ form a
probability distribution in each block.

Unit weights and singleton blocks give the MMDA path LP. Allowing
source blocks and weights depending on the last edge gives the GMMDA
version.

\paragraph{Degree normalization.}
Suppose we start with lower bounds in \eqref{eq:general-degree}.
Process the paths from the roots downward. If the weighted child
mass at $p$ exceeds $Kx_p$, scale the masses of \emph{all} strict
extensions of $p$ by the same factor to make the constraint tight.
Every degree constraint strictly below $p$ scales on both sides.
Packing bounds below $p$ scale in the same way, and at $p$ and its
ancestors the packed mass can only decrease. This preserves the
source masses and never increases an extension ratio $x_q/x_p$
with positive denominator. The same argument gives feasibility at
any smaller positive target.

\paragraph{Prefix monotonicity.}
Conditional packing at $(p,\pathend(q))$, together with source
selection, gives
\begin{equation}\label{eq:prefix-monotonicity}
 0\le x_q\le x_p\le1\qquad(p\preceq q).
\end{equation}
Thus the support of $x$ is prefix-closed, and a zero--one
solution gives an integral family of value at least $K$.
Conversely, the incidence vector of any such family satisfies the
LP with degree lower bounds, so normalization gives a feasible
fractional solution. Before rounding, we discard all zero-mass paths, including any
singleton sources of zero mass.

\subsubsection{Conditioning and depth bounds}
\label{sec:path-lp-properties}
\paragraph{Conditioning on a prefix.}
Suppose we have chosen $p$ and wish to continue below it. To give
$p$ mass one, we divide the masses in $\Paths(p)$ by $x_p$.
Global packing alone would now give a bound of $1/x_p$ on the use
of each vertex. Conditional packing gives the bound of one we need.
In the \emph{single-source path LP rooted at $p$}, we keep the
paths in $\Paths(p)$, give $p$ mass one, and impose degree,
conditional packing, and nonnegativity. For $x_p>0$, the resulting
\emph{conditioned solution} is
\begin{equation}\label{eq:prefix-conditioning}
 x^{(p)}_q=\frac{x_q}{x_p}\qquad(q\in\Paths(p)).
\end{equation}
Rescaling preserves degree and conditional packing throughout
$\Paths(p)$. In particular, for any vertex $v$,
\[
 \sum_{\substack{q\in\Desc(p)\\\pathend(q)=v}} x^{(p)}_q
 =\frac{1}{x_p}\sum_{\substack{q\in\Desc(p)\\\pathend(q)=v}}x_q
 \le 1
\]
by conditional packing at $(p,v)$. No strict extension can return
to $\pathend(p)$, since paths are simple. Thus the root and its
descendants together respect every vertex capacity. We retain the
entire prefix $p$ when we recurse, so both the available extensions
and their weights are unchanged.

\paragraph{Depth-mass bounds.}
With unit weights, the total mass of the children of $p$ is at
most $Kx_p$, that of its grandchildren is at most $K^2x_p$, and
so on. With general weights, each step contributes the weight of
the corresponding edge in the path forest. For $h\ge1$ this gives
the \emph{depth-mass bound} below $p$ at depth $h$,
\begin{equation}\label{eq:depth-mass-bound}
 \sum_{q\in\Desc_h(p)}x_q
       \prod_{p\prec z\preceq q}w_z\le K^h x_p.
\end{equation}
For $h=1$, this follows from degree at $p$; the sum is zero if $p$
is terminal.
For the inductive step, group depth-$(h+1)$ paths by their parents at
depth $h$ and apply degree at each nonterminal parent; terminal
parents contribute nothing.
For a path forest $F$ with weighted degree at most $D$ at every
nonterminal path, the same argument gives the \emph{tree depth-mass
bound}: for $p\in F$ and $h\ge1$,
\begin{equation}\label{eq:tree-depth-mass-bound}
 \sum_{q\in\Desc_h^F(p)}
       \prod_{p\prec z\preceq q}w_z\le D^h.
\end{equation}
For unit weights, \eqref{eq:tree-depth-mass-bound} simply bounds
the number of descendants at depth $h$. We will often divide each
weight by a common scale $c>0$. This divides each product by $c^h$,
giving bounds $(K/c)^h x_p$ and $(D/c)^h$, respectively.

\subsection{Path-LP rounding and its consequences}
\label{sec:graph-consequences}
The main technical result rounds this LP with a constant-factor loss
in degree and an additive loss of at most $\delta$. Let $N$ be the
total encoding length of the explicitly listed paths, their weights,
and the supplied fractional solution. Throughout the paper we assume
that explicitly supplied numerical data are rational and encoded in
binary. Running times include polynomial dependence on their encoding
length.

\begin{theorem}[Path-LP rounding]\label{thm:main-rounding}
Given a feasible degree-$K$ solution to
\eqref{eq:general-path-lp}, an algorithm constructs an integral solution
$F$ of value at least $K/2^{17}-\delta$ in expected polynomial time
in $N$. The output has one root per source block.
\end{theorem}

To obtain the graph guarantees in \cref{sec:main-results}, we apply
this theorem to paths of logarithmic length. As in earlier
work~\cite{BCG09,BR23}, a height bound makes the path collection
quasipolynomial in size. The following weighted height-reduction
lemma shows that this restriction loses at most $\delta$ in degree.

\begin{lemma}[Height reduction]\label{lem:weighted-height}
A weighted arborescence on at most $n$ vertices, with edge weights
at most $\delta$ and value $D>\delta$, contains a subtree with the same
root, height at most $\lceil\log_2 n\rceil$, and value at least $D-\delta$.
It can be found in polynomial time, and each of its leaves is a leaf
of the original arborescence.
\end{lemma}

The proof is given in Appendix~\ref{app:height-reduction}.

Enumerate all simple source paths of length at most
$H=\lceil\log_2 n\rceil$. The resulting LP has size $n^{O(\log n)}$.
The degree constraints still apply at nonsink endpoints, including
those at depth $H$. If a source block contains a sink, we first choose
that sink as a singleton tree and remove the block. No other tree can
use a source of this block. We restore the singleton trees at the end.

\begin{proof}[Proof of \cref{thm:graph-approximation,cor:small-weights}]
If the claimed bound is positive, \cref{lem:weighted-height} gives a
family of height at most $H$ and value at least $\OPT-\delta$.
This family, whose leaves are still sinks of $G$, gives a feasible LP
solution on the enumerated paths at target $\OPT-\delta$.
Searching over powers of two therefore gives a feasible target
$K>(\OPT-\delta)/2$. By \cref{thm:main-rounding} we obtain value at least
\[
  \frac{K}{2^{17}}-\delta
  >\frac{\OPT-\delta}{2^{18}}-\delta.
\]
For small optima the bound may be nonpositive. We therefore also
find a family of positive value by the standard vertex-splitting
flow construction with unit vertex capacities. Connect a supersource
through one capacity-one node per remaining source block to its sources,
and connect sinks to a supersink, omitting graph arcs entering possible
sources. Since $\OPT>0$, an integral flow of value equal to the number
of remaining blocks exists and gives vertex-disjoint source-to-sink
paths, one per block. We return the better of the two solutions.
The expected running time is $n^{O(\log n)}$.

Finally, $\delta\le2^{-20}\OPT$ gives
\[
  \frac{\OPT-\delta}{2^{18}}-\delta
  \ge\frac{\OPT}{2^{19}},
\]
which proves \cref{cor:small-weights}.
\end{proof}

\begin{proof}[Proof of \cref{cor:unweighted,thm:mmda-intro}]
The zero-optimum and all-singleton cases are immediate. In the
remaining case, let $\Delta$ be the optimum after removing the blocks
satisfied by singleton trees, and put $C=2^{18}$. The algorithm
returns an integer degree $d$ satisfying
\[
  d>\frac{\Delta-1}{C}-1.
\]
The flow solution ensures $d\ge1$. Rearranging the bound and using
that $\Delta$ and $d$ are integers gives $\Delta\le C(d+1)$. Since
$d\ge1$, we obtain
\[
  \Delta\le C(d+1)\le2Cd.
\]
Thus it is a $2^{19}$-approximation for unweighted GMMDA and MMDA,
with the same expected running time.
\end{proof}

The rest of the paper proves \cref{thm:main-rounding}. We begin in
\cref{sec:2} by separating it into two rounding problems, then develop
their proofs through simpler special cases.

\section{Two rounding problems and a roadmap}\label{sec:2}\label{sec:roadmap}

Suppose we could round the path LP separately for each source.
Even if every resulting tree had large degree, we might have little
choice left when two trees use the same vertices. We would like
to have several trees to choose from at each source, with some
control over how often they use any given path.

To obtain this flexibility, we allow an arbitrary nonnegative cost
on each path. We ask for a tree that retains large degree and costs
no more than a discounted fractional solution. The tree we find
may depend on the costs. By LP duality, a guarantee for every choice
of costs gives a \emph{single} distribution over trees that satisfies
all the desired path bounds simultaneously.

This leads to two rounding problems.
\begin{enumerate}[leftmargin=*,itemsep=\smallskipamount]
\item \emph{Minimum-cost single-source rounding.} Given nonnegative
costs on paths, construct an arborescence below one source that retains
large degree and whose cost is bounded by the fractional solution.
\item \emph{Rounding arborescence configurations.} Given a distribution
over candidate arborescences for each source block, choose one candidate
per block and prune them to vertex-disjoint rooted subtrees while
retaining large degree.
\end{enumerate}
Within each block, the source masses in the LP tell us how to mix
the distributions for its possible roots. This gives a fractional
solution to the second problem. We make this connection precise
below and then outline the two rounding algorithms.

Bamas and Rohwedder~\cite[full version, Lemma~8 and Section~5]{BR23}
also separate single-source construction from conflict resolution.
In layered instances, they
combine the sources using a Haxell-type augmenting-tree argument;
their full algorithm treats general graphs through a layered
representation and further congestion reduction. Here the
single-source cost guarantee supplies the candidate distributions,
and partial resampling lets us resolve conflicts between the chosen trees.

\paragraph{Parameters for the two rounding guarantees.}
Fix a degree-$K$ path-LP solution $x$, with path weights at most
$\delta$, and recall $z_s=x_{(s)}$. The two guarantees use the
following shared parameters.
\begin{center}
\begin{tabular}{@{}ll@{}}
\toprule
Parameter & Meaning \\
\midrule
$K$ & Degree of the given path-LP solution \\
$\delta$ & Upper bound on path weights \\
$\sigma=K/2^{13}$ & Degree scale used for rounding and pruning \\
$\gamma=2^{-9}$ & Depth discount in cost estimates and path marginals \\
$\varepsilon=\delta/\sigma$ & Path-weight bound in units of $\sigma$ \\
\bottomrule
\end{tabular}
\end{center}
Single-source rounding retains degree greater than
$6\sigma-\delta$. Configuration rounding retains degree at least
$\sigma/16-\delta=K/2^{17}-\delta$. The integer $d$
in the unweighted construction is a target degree, while $D$ in
congestion reduction is the working degree of the selected trees.
In the main application, $D=4\sigma$.

\subsection{Minimum-cost single-source rounding}\label{sec:single-source-interface}
The path-LP solution $x$ stays fixed as the costs vary. We may,
for instance, put a high cost on paths to vertices needed by other
sources.

To allow for recursive calls, we state the guarantee below any prefix
$p$ with $x_p>0$. We condition on $p$ as in \eqref{eq:prefix-conditioning}
and discount each descendant's normalized mass by $\gamma$ per level.

For nonnegative costs $g$ on the strict extensions of $p$, this gives
the cost estimate
\begin{equation}\label{eq:3.2}
 \Gamma_p(g)=\frac1{x_p}\sum_{h\ge1}\gamma^h
                      \sum_{z\in\Desc_h(p)}x_zg(z).
\end{equation}
Here $g(A)=\sum_{z\in A}g(z)$. We ask for a tree whose cost below its
root is at most this estimate, while keeping a constant fraction of
the LP degree, up to the additive loss $\delta$.

\begin{theorem}[Minimum-cost single-source rounding]\label{thm:3.1}
Suppose $6\sigma-\delta>0$. For every prefix $p$ with $x_p>0$ and
nonnegative cost vector $g$, a deterministic polynomial-time
algorithm returns a collision-free path tree $T_p$ rooted at $p$ such that
\begin{equation}\label{eq:3.3}
 \val(T_p)>6\sigma-\delta,\qquad
 g(T_p\setminus\{p\})\le\Gamma_p(g).
\end{equation}
\end{theorem}

At a source $s$, the coefficient of $g(p)$ in $\Gamma_{(s)}(g)$
is $\gamma^{|p|}x_p/z_s$. We will use precisely this coefficient
as an upper bound on the probability of choosing $p$. The factor
$\gamma$ per level will be important when we bound the cost of
resolving intersections deep in the trees.

\begin{corollary}[Distributions with bounded marginals]\label{cor:3.2}
If $6\sigma-\delta>0$, then for every $s$ with $z_s>0$ one can construct a
distribution $\mu_s$ over arborescences rooted at $s$
of value greater than $6\sigma-\delta$ such that
\begin{equation}\label{eq:3.10}
 \Pr_{T\sim\mu_s}(p\in T)\le\gamma^{|p|}x_p/z_s
 \qquad(p\succ(s)).
\end{equation}
The distribution is over at most $n_s+1$ trees, where $n_s$ is the
number of nonroot paths from $s$. Its construction takes
polynomial time, and sampling takes expected polynomial time.
\end{corollary}

\begin{proof}
Set $y_p=\gamma^{|p|}x_p/z_s$ for $p\succ(s)$, and let $\chi^T$
be the incidence vector of the nonroot paths in a candidate tree $T$.
We seek coefficients satisfying
\[
 \lambda_T\ge0,\qquad \sum_T\lambda_T=1,\qquad
 \sum_T\lambda_T\chi^T\le y.
\]
If this system were infeasible, LP duality would give a nonnegative
cost vector $g$ and a number $\beta>g\cdot y$ such that
$g\cdot\chi^T\ge\beta$ for every candidate tree. But
\cref{thm:3.1} returns a tree with $g\cdot\chi^T\le g\cdot y$,
contradicting this inequality.

For the construction, use the ellipsoid-based metarounding procedure
of Carr and Vempala~\cite{CV02}. It searches for such a dual witness,
normalized by $\beta\ge g\cdot y+1$. After checking this condition
and $g\ge0$, a call to \cref{thm:3.1} supplies a violated tree
inequality $g\cdot\chi^T\ge\beta$. The procedure records
polynomially many such trees and finds feasible coefficients for
the displayed system restricted to them. These coefficients define
$\mu_s$. Its support can be reduced to at most $n_s+1$ trees while
preserving all path marginals.
\end{proof}

\subsection{Rounding arborescence configurations}\label{sec:arborescence-configurations}
In the configuration LP for Santa Claus, a configuration specifies
a bundle for one player. Here it specifies an entire arborescence,
including the choice of its root. Each such tree is already
collision-free. The only conflicts left to resolve are between trees
chosen for different blocks.

For $s$ with $z_s>0$, let $\mathcal T_s$ be the family of collision-free
path trees rooted at $(s)$ with value greater than $6\sigma-\delta$.
An \emph{arborescence configuration} for block $B_i$ is a pair $(s,T)$
consisting of a source in the block and a candidate tree rooted there.
Thus the configuration family is
\[
 \mathcal C_i=\{(s,T):s\in B_i,\ z_s>0,\ T\in\mathcal T_s\}.
\]
Write $\mathcal C=\bigcup_i\mathcal C_i$ for all configurations.
For a configuration $C=(s,T)$, write $s(C)=s$ and $T(C)=T$.
The variable $\lambda_C$ is the probability of choosing $C$ in its
block. The \emph{arborescence configuration LP associated with $x$}
requires $\lambda_C\ge0$ and
\begin{subequations}\label{eq:arborescence-configuration-lp}
\begin{align}
 \sum_{C\in\mathcal C_i}\lambda_C&=1
 &&(i=1,\ldots,r),\label{eq:tree-config-blocks}\\
 \sum_{C:\,p\in T(C)}\lambda_C&\le\gamma^{|p|}x_p
 &&(p\in\Paths,\ |p|>0).\label{eq:tree-config-marginals}
\end{align}
\end{subequations}
Thus \eqref{eq:tree-config-blocks} requires one distribution per
block, and \eqref{eq:tree-config-marginals} bounds the probability
of using each nonroot path $p$ by $\gamma^{|p|}x_p$.
We call these the \emph{block-selection constraints} and the
\emph{path-marginal bounds}, respectively.

\begin{theorem}[Arborescence configuration rounding]\label{thm:tree-config-rounding}
Given $x$ and a feasible solution to
\eqref{eq:arborescence-configuration-lp}, with its positive-mass
configurations listed, an algorithm chooses one configuration per
block and returns vertex-disjoint subtrees with the same roots and
value at least $K/2^{17}-\delta$, whenever this bound is positive.
The running time is expected polynomial in the size of the path
collection, $x$, and the listed configurations.
\end{theorem}

\subsection{Proof of the rounding theorem}
\label{sec:path-rounding-proof}
\begin{proof}[Proof of \cref{thm:main-rounding}]
If $K/2^{17}-\delta\le0$, return one singleton source per
block; the value is nonnegative.

Suppose now that $K/2^{17}-\delta>0$, so $6\sigma-\delta>0$ as well.
The single-source guarantee and \cref{cor:3.2} give a distribution
$\mu_s$ for each source with $z_s>0$. In block $B_i$, first choose
$s$ with probability $z_s$, then choose $T$ according to $\mu_s$.
The resulting configuration masses are
\begin{equation}\label{eq:tree-config-from-duality}
 \lambda_{(s,T)}=z_s\mu_s(T).
\end{equation}
Every tree in these distributions has value greater than
$6\sigma-\delta$, as required for a configuration. To check block
selection, use that each $\mu_s$ is a probability distribution and
apply source selection in $B_i$:
\[
 \sum_{C\in\mathcal C_i}\lambda_C
 =\sum_{\substack{s\in B_i\\z_s>0}}z_s
       \sum_{T\in\mathcal T_s}\mu_s(T)
 =\sum_{s\in B_i}z_s=1.
\]
To check the path marginals, fix a nonroot path $p$ and let $s=s(p)$.
Only configurations rooted at $s$ can contain $p$, so the
single-source marginal bound~\eqref{eq:3.10} gives
\[
 \sum_{C:\,p\in T(C)}\lambda_C
 =z_s\Pr_{T\sim\mu_s}(p\in T)
 \le z_s\gamma^{|p|}\frac{x_p}{z_s}
 =\gamma^{|p|}x_p.
\]
Hence \cref{thm:tree-config-rounding} applies and gives the desired
family. By \cref{cor:3.2}, the distributions have polynomial support
and can be constructed in polynomial time. The expected running time
is therefore polynomial in the path-LP input size.
\end{proof}

\clearpage
\subsection{Roadmap for the proofs}\label{sec:rounding-overview}
We first prove the result for MMDA and unweighted GMMDA in
Sections~\ref{sec:unweighted-single-source}--\ref{sec:5}.
Only the single-source construction needs to be changed for general
weights. We give that construction in \cref{sec:3}.

\paragraph{Choosing one tree.}
In a layered graph, all paths from a source to a given vertex have
the same length. This makes a simple greedy algorithm possible.
After constructing a tree below one child, we block its vertices and
continue with the next child. Counting the vertices selected at each
depth suffices to bound the fractional mass we have blocked.

In a general graph, a vertex deep in one branch may also be a child
of the root. We therefore charge a selected subtree for the fractional
mass it blocks, wherever that mass occurs. In
\cref{sec:unweighted-single-source} we show how to combine this
blocking cost with the given path costs. Choosing a subtree of small
combined cost leaves enough choices for the remaining children
while meeting our cost bound.

\paragraph{Resolving intersections.}
In \cref{sec:4} we first consider a simpler problem in which each
block chooses a bundle of resources. If two bundles share a resource,
we give it to the bundle that values it more. The loss is the smaller
of the two values. Weighted star selection lets us control this loss
for every chosen bundle by resampling two choices at a time.

For trees, deleting one occurrence of a shared vertex also removes
its descendants. Its parent may be left with too few children and
may itself have to be deleted. A pruning argument allows us to charge for
this possibility in advance. We can again resolve a conflict by
marking the less costly occurrence for deletion. At which depths can we afford to do this?

Consider the initial independent choices of trees and fix a depth
interval $[m,2m)$, where $m$ is a power of two. By
\eqref{eq:tree-config-marginals} and global packing, the expected
number of competing occurrences at any vertex in this interval is
at most $\gamma^m$. In one tree, the expected sum of pruning charges
at depth $h$ is at most $16^h$. Even at the far end of the interval,
$\gamma^m 16^{2m}=2^{-m}$. This is why we can afford to resolve
all conflicts within each interval (\cref{sec:4.2}).

\paragraph{Removing the logarithmic loss.}
This leaves at most one occurrence of a vertex in each depth
interval $[2^j,2^{j+1})$. At height $H$, sharing each vertex among
these occurrences costs a factor of $O(\log(H+1))$. This already
gives an $O(\log\log n)$-approximation for MMDA.

In \cref{sec:5} we reduce the number of occurrences to a constant
before assigning the vertices. At each parent we partition the children into two parts
of nearly equal weight. Several stages of resampling determine
which part each parent keeps. However often we change this choice,
the parent gives up only one of its two original parts. Each stage
also marks excess occurrences. By charging each parent in only one
stage, we can prune all the marks together at a constant loss in degree.

\paragraph{Weighted single-source rounding.}
With weighted edges, we must control the total weight of the chosen
children. In \cref{sec:3} we use pipage rounding to choose them
together, allowing collisions between their subtrees. Once the other
subtrees are fixed, collisions with them become additive path costs
for the next subtree. This lets us use the same recursive cost
guarantee as before. We remove repeated vertices at the end using
the local pruning lemma from \cref{sec:5}.

\clearpage
\section{Single-source rounding in unweighted graphs}
\label{sec:unweighted-single-source}

This section proves the single-source guarantee for unit weights,
so $\delta=1$. The input is a degree-$K$ path-LP solution, and
$d\ge1$ is the integer degree we aim to retain. We obtain degree $d$
when $K\ge4d$ in layered graphs, and a minimum-cost guarantee when
$K\ge1024d$ in general
graphs. The latter uses the same depth discount $\gamma=2^{-9}$
as the single-source guarantee in \cref{sec:single-source-interface}.
All polynomial running-time bounds in this section are measured in
the size of the explicit path collection, the supplied LP solution,
and any given cost vector.

Both constructions build a tree by selecting one child subtree at a
time. In the layered case, a recursive depth-first search can scan
children in a fixed order. We use a potential function to prove
that the search succeeds. The algorithm itself never evaluates it. In general graphs,
we must also control which subtrees are selected. We do so by assigning
costs that measure their effect on future choices. The resulting cost
guarantee also supplies the distributions needed for multisource rounding.

\subsection{Layered graphs: a greedy construction}
\label{sec:layered-greedy}
A graph is \emph{layered} if every edge goes from one layer to the next.
Thus, all paths from the source to a vertex have the same length.

\begin{proposition}[Layered single-source rounding]
\label{prop:layered-greedy}
For every integer $d\ge1$, a feasible single-source path-LP solution of
degree $K\ge4d$ on a layered graph can be rounded deterministically to
an arborescence of degree at least $d$ in polynomial time.
\end{proposition}

\paragraph{Greedy algorithm.}
Fix an integer $d\ge1$ and start at the source with no vertices selected.
At any prefix $p$, we try to recursively construct a tree below it while
avoiding the already selected vertices, which form the \emph{blocking
set} $B$. If $\pathend(p)\in B$, report failure. If $p$ is terminal,
return the singleton tree. Otherwise, scan the children
of $p$ in a fixed order. For each child, recursively try to build a tree
below it avoiding the current blocking set. After each success, add all
vertices of the returned tree to $B$ before continuing the scan. Once
$d$ child trees have been obtained, return their union with $p$ as a tree
below $p$. If the scan ends without finding enough child trees, discard
the trees constructed during this call, remove their vertices from $B$,
and report failure.

\begin{proof}[Proof of \cref{prop:layered-greedy}]
We analyze the search by tracking the fractional mass excluded by
previous selections. The potential below gives a sufficient condition
for a recursive call at $p$ to succeed.

\proofparagraph{Inductive claim.}
To measure the effect of $B$ below $p$, we sum the fractional mass
ending at blocked vertices, with a discount for each level. Define
\[
 \Psi_p(B)=\frac1{x_p}\sum_{h\ge1}(2d)^{-h}
          \sum_{\substack{z\in\Desc_h(p)\\\pathend(z)\in B}}x_z.
\]
We prove that a recursive call succeeds whenever
\begin{equation}\label{eq:layered-success-condition}
 \pathend(p)\notin B\qquad\text{and}\qquad\Psi_p(B)<1.
\end{equation}
The claim is immediate when $p$ is terminal. For the inductive step,
suppose that $j$ child trees have been constructed and $j<d$. We show
that an unblocked child still has potential less than one, so the
inductive hypothesis supplies the next child tree.

Suppose $p$ satisfies \eqref{eq:layered-success-condition} and $j<d$
child trees have been selected. Let $B'$ be the current blocking set,
consisting of $B$ and the vertices in these trees. We first bound the
increase in potential caused by these selections. Each selected child
tree has at most $d^{h-1}$ vertices at distance $h$ below $p$.
For each newly blocked vertex $v$ at distance $h$ below $p$, every
extension of $p$ ending at $v$ has this same length, since the graph is
layered. Conditional packing at $(p,v)$, restricted to $\Desc_h(p)$, gives
\[
 \sum_{\substack{z\in\Desc_h(p)\\\pathend(z)=v}}x_z\le x_p.
\]
Thus this vertex contributes at most $(2d)^{-h}$ to $\Psi_p$, giving
\[
 \Psi_p(B')-\Psi_p(B)
 \le\sum_{h\ge1}\frac{jd^{h-1}}{(2d)^h}
 =\frac jd<1,
\]
so $\Psi_p(B')<2$.

The children with $\Psi_q(B')\ge1$ have total mass at most
$\sum_{q\in\Ch(p)}x_q\Psi_q(B')$, since $x_q\le x_q\Psi_q(B')$
for each such child. Adding the blocked mass and using the definition
of $\Psi_p$, the total mass of unsuitable children is at most
\[
 \sum_{\substack{q\in\Ch(p)\\\pathend(q)\in B'}}x_q
 +\sum_{q\in\Ch(p)}x_q\Psi_q(B')
 =2d x_p\Psi_p(B')<4dx_p\le Kx_p.
\]
Since the degree constraint at $p$ gives $\sum_{q\in\Ch(p)}x_q=Kx_p$,
some child $q$ satisfies $\pathend(q)\notin B'$ and $\Psi_q(B')<1$.

Such a child has not yet been tried. A previously selected child has
its root in $B'$. If $q$ had been tried and failed earlier, its
blocking set and potential would have been no larger, so the inductive
hypothesis would have guaranteed success then. Thus the scan reaches
a suitable child, and the inductive hypothesis gives a new child tree.
We can continue selecting child trees until there are $d$ of them,
which proves the claim.

At the source, $B=\varnothing$ satisfies the success condition, so the
procedure returns the desired arborescence. Each prefix is tried at
most once, so the running time is polynomial.
\end{proof}

\subsection{General graphs: costs for the recursive selection}
\label{sec:why-single-source-costs}\label{sec:unit-damage-costs}
We now prove the minimum-cost guarantee for general graphs. Recall
that $\Gamma_p$ is the cost estimate from \eqref{eq:3.2}, with
$\gamma=2^{-9}$.

\begin{theorem}[Unweighted minimum-cost rounding]
\label{thm:unweighted-single-source}
Let $d\ge1$ be an integer and let $x$ be a feasible single-source path-LP
solution with unit weights and degree $K\ge1024d$. For every prefix
$p$ with $x_p>0$ and nonnegative path costs $g$, one can
deterministically construct
a collision-free path tree $T_p$ of degree $d$ rooted at $p$ such that
\begin{equation}\label{eq:unit-cost-guarantee}
 g(T_p\setminus\{p\})
 \le \Gamma_p(g)=\frac1{x_p}\sum_{h\ge1}\gamma^h
              \sum_{z\in\Desc_h(p)}x_zg(z).
\end{equation}
The algorithm runs in polynomial time.
\end{theorem}

The search still constructs one child subtree at a time and blocks
its vertices before choosing the next child. What changes is the
effect of blocking a vertex. A vertex selected far below $p$ may also
be reached by a much shorter extension of $p$. Blocking it then removes
fractional mass close to $p$, where it contributes more to the potential.
Counting selected vertices at each depth no longer bounds this increase.

We therefore charge each vertex for the mass it blocks at $p$ and
choose children by their estimated subtree cost. The recursive call
must control both this new blocking cost and the objective cost passed
down from its parent. We define the two costs next, then show that a
cheap child remains available until all $d$ child trees have been selected.

\paragraph{Parameters for the recursive selection.}
Fix $d$ and $K\ge1024d$ as in the theorem. We use two local parameters:
\[
 \lambda=4d,\qquad \eta=2d,\qquad \frac\eta K\le\gamma=2^{-9}.
\]
The factor $1/\lambda$ discounts blocked mass at each level, while
$\eta$ is the expected number of children in the subtree used to
estimate cost. Both remain fixed throughout the recursion.
A recursive call at $p$ receives a blocking set $B$ and nonnegative
path costs $c$. We call these the \emph{inherited costs}, since they
carry the objective of the parent call. The current call must bound
their total as well as the new blocking cost below $p$.

\paragraph{Blocking costs and potential.}
The quantities $a_p$ and $\Phi_p$ have the same form as the blocking
potential in the layered case, with discount factor $1/\lambda$ in
place of $1/(2d)$. Define
\begin{equation}\label{eq:unit-blocked-potential}
 a_p(v)=\frac1{x_p}\sum_{h\ge1}\lambda^{-h}
       \sum_{\substack{z\in\Desc_h(p)\\\pathend(z)=v}}x_z,
 \qquad \Phi_p(B)=\sum_{v\in B}a_p(v).
\end{equation}
Here $a_p(v)$ is the discounted fractional mass below $p$ ending at
$v$. It is exactly the increase in $\Phi_p$ when a previously
unblocked vertex $v$ is added to $B$. Thus adding a tree to
$B$ increases $\Phi_p$ by at most the sum of $a_p(v)$ over its vertices.

\paragraph{Estimating the cost of a subtree.}
The cost of selecting a child includes the descendants selected below
it. To estimate this total, consider a random subtree rooted at $p$:
for every selected nonterminal path $u$, select each child $q$
independently with probability $(\eta/K)x_q/x_u$. The degree constraint
at $u$ gives $\eta$ selected children in expectation. A descendant $z$ at
distance $h$ from $p$ is selected with probability
$(\eta/K)^h x_z/x_p$, since the conditional ratios telescope along
its path. The expected cost of this subtree, excluding the root $p$,
is therefore
\begin{equation}\label{eq:unit-cost-benchmark}
 E_p(c)=\frac1{x_p}\sum_{h\ge1}(\eta/K)^h
                  \sum_{z\in\Desc_h(p)}x_zc(z).
\end{equation}
Including the root gives the estimate for the whole subtree,
\[
 \widehat E_p(c)=c(p)+E_p(c).
\]
These expectations guide a deterministic construction; no random
subtree is sampled. The expected number $\eta=2d$ of children exceeds
our target $d$, leaving slack to avoid blocked choices, while remaining
below the LP degree $K$.

\subsection{The recursive construction and its analysis}
\label{sec:unit-direct-proof}\label{sec:unit-priced-greedy}
Keep $K\ge1024d$, $\lambda=4d$, and $\eta=2d$ fixed. We strengthen
\cref{thm:unweighted-single-source} to handle inherited costs and
blocked vertices at every recursive call.

\begin{lemma}[Recursive selection]\label{lem:unit-recursive-selection}
Let $p$ be a prefix with $x_p>0$, let $B$ be a set of graph vertices,
and let $c$ be a nonnegative path-cost function. If
$\pathend(p)\notin B$ and $\Phi_p(B)<1$, the recursive algorithm below
constructs a collision-free degree-$d$ tree $T_p$ rooted at $p$,
avoiding $B$, with
\begin{equation}\label{eq:unit-recursive-invariant}
 c(T_p\setminus\{p\})\le E_p(c),\qquad
 \sum_{z\in T_p\setminus\{p\}}a_p(\pathend(z))<2.
\end{equation}
\end{lemma}
The first bound preserves the objective inherited from the parent
call. The second controls the increase in $\Phi_p$ as descendants are
selected. We enforce both bounds through a single combined cost.

\begin{samepage}
\paragraph{Recursive algorithm.}
A call at $p$ receives $B$ and $c$. If $p$ is terminal, return
$\{p\}$. Otherwise, combine the inherited cost and the blocking cost,
each divided by its allowed bound in \eqref{eq:unit-recursive-invariant}:
\[
 \widehat c_p(z)=\frac{c(z)}{E_p(c)}+\frac12a_p(\pathend(z)).
\]
If $E_p(c)=0$, omit the first term, since every descendant then
has zero $c$-cost. Keep $\widehat c_p$ fixed during this call.
A total combined cost below one suffices for both bounds in
\eqref{eq:unit-recursive-invariant}. We will spend less than $1/d$
on each of the $d$ child trees.

Given the current blocking set $B'$, the \emph{available} children
are precisely those for which the recursive call meets the hypotheses
of \cref{lem:unit-recursive-selection}. They form the set
\[
 \mathcal G_p(B')=
 \{q\in\Ch(p):\pathend(q)\notin B',\ \Phi_q(B')<1\}.
\]
Start with $B'=B$ and repeat the following steps until we have
constructed $d$ child trees.
\begin{enumerate}[leftmargin=*,itemsep=0pt]
\item Choose $q\in\mathcal G_p(B')$ minimizing
$\widehat E_q(\widehat c_p)=\widehat c_p(q)+E_q(\widehat c_p)$,
using fixed tie-breaking.
\item Recursively construct $T_q$ with blocking set $B'$ and
inherited cost function $\widehat c_p$.
\item Add the graph vertices represented by $T_q$ to $B'$.
\end{enumerate}
Return the union of $p$ and the $d$ child trees.
\end{samepage}

\begin{proof}[Proof of \cref{lem:unit-recursive-selection}]
We induct on the maximum length of an extension of $p$.
If $p\in\mathcal L$, return $\{p\}$; both costs are zero.
Otherwise, assume the lemma for every child of $p$ and every
nonnegative inherited cost function. We show that the average combined cost is small and that previous
selections exclude only a small fraction of the child mass. Together
these bounds give a cheap available child as long as fewer than
$d$ child trees have been constructed.

\proofparagraph{Bounding the average blocking cost.}
A path selected at depth $i$ may block fractional mass at a
different depth $j$. We group both contributions by their common
endpoint. Our goal is to bound $E_p(a_p\circ\pathend)$, the expected total blocking cost
of a subtree when the charge for a path $z$ is $a_p(\pathend(z))$.
For a vertex $v$, write
\[
 n_h(v)=\frac1{x_p}
       \sum_{\substack{z\in\Desc_h(p)\\\pathend(z)=v}}x_z.
\]
This is the normalized fractional mass reaching $v$ at distance $h$
from $p$. For each vertex $v$, conditional packing at $(p,v)$ gives
\[
 \sum_{h\ge1}n_h(v)\le1.
\]
For each depth $h$, the depth-mass bound~\eqref{eq:depth-mass-bound}
below $p$ gives
\[
 \sum_v n_h(v)\le K^h.
\]
In particular, each $n_h(v)$ is at most one. Bounding either factor
in $n_i(v)n_j(v)$ by one and summing the other gives
\[
 \sum_v n_i(v)n_j(v)
 \le\min\left\{\sum_v n_i(v),\sum_v n_j(v)\right\}
 \le K^{\min(i,j)}.
\]

By definition, $a_p(v)=\sum_{j\ge1}\lambda^{-j}n_j(v)$.
Substituting this into the definition of $E_p$ gives
\begin{equation}\label{eq:unit-charge-energy}
\begin{aligned}
 E_p(a_p\circ\pathend)
 &=\sum_{i\ge1}(\eta/K)^i\sum_v n_i(v)a_p(v)\\
 &=\sum_{i,j\ge1}(\eta/K)^i\lambda^{-j}
                         \sum_v n_i(v)n_j(v)\\
 &\le\sum_{i,j\ge1}(\eta/K)^i\lambda^{-j}K^{\min(i,j)}.
\end{aligned}
\end{equation}
To evaluate the last sum, separate $j\ge i$ from $j<i$.
The two geometric sums are
\[
\begin{aligned}
 \sum_{i\ge1}\sum_{j\ge i}(\eta/K)^i\lambda^{-j}K^i
 &=\frac{\eta/\lambda}{1-\eta/\lambda}
      \frac1{1-1/\lambda},\\
 \sum_{j\ge1}\sum_{i>j}(\eta/K)^i\lambda^{-j}K^j
 &=\frac{\eta/\lambda}{1-\eta/\lambda}
      \frac{\eta/K}{1-\eta/K}.
\end{aligned}
\]
Here $\eta/\lambda=1/2$, $1/\lambda\le1/4$, and
$\eta/K\le1/512$. Consequently,
\[
 E_p(a_p\circ\pathend)
 \le\frac{\eta/\lambda}{1-\eta/\lambda}
       \left(\frac1{1-1/\lambda}
             +\frac{\eta/K}{1-\eta/K}\right)
 \le\frac43+\frac1{511}<\frac32.
\]

\proofparagraph{Combining the two costs.}
For the combined cost $\widehat c_p$ used by the algorithm, linearity
of $E_p$ and the blocking-cost estimate give
\[
 E_p(\widehat c_p)
 \le1+\frac12E_p(a_p\circ\pathend)<1+\frac34=\frac74.
\]
It suffices to find a child tree of combined cost less than $1/d$
at each step. After $d$ steps the total will be less than one,
as required.

\proofparagraph{Averaging the child-subtree estimates.}
For each child $q$, the quantity $\widehat E_q(\widehat c_p)$ estimates
the combined cost of its entire subtree, including $q$ itself.
Splitting the descendants of $p$ according to their first child gives
\[
 E_p(\widehat c_p)
 =\frac{\eta}{Kx_p}\sum_{q\in\Ch(p)}
    x_q\bigl(\widehat c_p(q)+E_q(\widehat c_p)\bigr).
\]
Since the degree constraint at $p$ gives $\sum_{q\in\Ch(p)}x_q=Kx_p$,
this identity expresses the weighted average of the child-subtree
estimates as
\begin{equation}\label{eq:unit-cost-recursion}
 \frac1{Kx_p}\sum_{q\in\Ch(p)}x_q\widehat E_q(\widehat c_p)
 =\frac1\eta E_p(\widehat c_p)<\frac7{4\eta}.
\end{equation}
Each $\widehat E_q$ estimates a whole subtree's cost; the displayed
average combines these estimates with weights $x_q/(Kx_p)$. To find
a cheap available child, we must retain this control after excluding
children blocked by earlier selections.

\proofparagraph{Bounding the mass of available children.}
Suppose $j<d$ child trees have been selected, each with combined cost
less than $1/d$. Let $B'$ consist of $B$ and all vertices in these
trees. Because $a_p(\pathend(z))\le2\widehat c_p(z)$, their total blocking
cost is at most $2j/d$. Hence
\[
 \Phi_p(B')-\Phi_p(B)\le\frac{2j}{d}<2,
 \qquad \Phi_p(B')<3.
\]
By the definition of $\mathcal G_p(B')$, the inductive hypothesis
applies to every available child.
Write $b_p(B')=\sum_{q\in\Ch(p):\,\pathend(q)\in B'}x_q$ for the mass
of children whose endpoints are blocked. Separating the depth-one
terms in $\Phi_p$ from the terms at greater depths gives the identity
\begin{equation}\label{eq:unit-potential-recursion}
 b_p(B')+\sum_{q\in\Ch(p)}x_q\Phi_q(B')
 =\lambda x_p\Phi_p(B').
\end{equation}
The children with $\Phi_q(B')\ge1$ have total mass at most
$\sum_qx_q\Phi_q(B')$, since each contributes at least its own mass
to this sum. Adding the blocked mass, the total mass of unavailable
children is therefore at most $\lambda x_p\Phi_p(B')<3\lambda x_p$.
Subtracting from the child mass $Kx_p$, given by the degree constraint
at $p$, gives
\[
 \sum_{q\in\mathcal G_p(B')}x_q
 >(K-3\lambda)x_p
 \ge\frac{253}{256}Kx_p
 >\frac{63}{64}Kx_p,
\]
where we used $\lambda=4d$ and $K\ge1024d$.

\proofparagraph{Selecting the next child tree.}
We can now combine the two estimates. The algorithm chooses an
available child $q$ minimizing
$\widehat E_q(\widehat c_p)$. Its estimate is at most the weighted
average over available children. All costs are nonnegative, so the
numerator of this average is bounded by the sum over all children;
the denominator is more than $63/64$ of the total child mass.
Using \eqref{eq:unit-cost-recursion}, we obtain
\[
\begin{aligned}
 \widehat E_q(\widehat c_p)
 &\le
 \frac{\sum_{t\in\mathcal G_p(B')}x_t\widehat E_t(\widehat c_p)}
      {\sum_{t\in\mathcal G_p(B')}x_t}\\
 &\le\frac{64}{63\eta}E_p(\widehat c_p)
 <\frac8{9d}<\frac1d.
\end{aligned}
\]
For the last bound, we used $E_p(\widehat c_p)<7/4$ and $\eta=2d$.

The recursive call at $q$ receives blocking set $B'$ and inherited
cost function $\widehat c_p$. In this call, $\widehat c_p$ plays the
role of $c$, and $a_q$ measures the new blocking costs below $q$.
Since $q$ is available, the inductive hypothesis gives a tree $T_q$
avoiding $B'$ whose cost below $q$ is at most $E_q(\widehat c_p)$.
Including the root $q$, its total cost is
\[
 \widehat c_p(T_q)
 \le\widehat c_p(q)+E_q(\widehat c_p)
 =\widehat E_q(\widehat c_p)<\frac8{9d}.
\]
Adding the returned tree's vertices to $B'$ preserves the bounds used
above. As long as $j<d$, they supply another available child with
combined cost below $1/d$, so the procedure obtains all $d$ child trees.

\proofparagraph{Verifying the returned tree.}
Let $T_p$ be the union of $p$ and these $d$ trees. Each child tree
avoids $B$ and all previously selected trees. No descendant of $p$
ends at $\pathend(p)$, since the paths are simple. Their union is therefore
a collision-free degree-$d$ tree avoiding $B$.

The combined cost of its descendants satisfies
\[
 \widehat c_p(T_p\setminus\{p\})<\frac89<1.
\]
If $E_p(c)>0$, the definition of $\widehat c_p$ gives
\[
 c(T_p\setminus\{p\})
 \le E_p(c)\widehat c_p(T_p\setminus\{p\})\le E_p(c).
\]
The same bound holds when $E_p(c)=0$, as all descendant costs are
then zero. The blocking cost is bounded by
\[
 \sum_{z\in T_p\setminus\{p\}}a_p(\pathend(z))
 \le2\widehat c_p(T_p\setminus\{p\})<2.
\]
This completes the induction. Each prefix is processed at most once,
and all costs, estimates, and available-child sets can be computed
in polynomial time in the explicit path-LP input size.
\end{proof}

\begin{proof}[Proof of \cref{thm:unweighted-single-source}]
Start at $p$ with $B=\varnothing$ and $c=g$. Then $\Phi_p(B)=0$,
so \cref{lem:unit-recursive-selection} gives cost at most $E_p(g)$.
Since $\eta/K\le\gamma$, the definition of $E_p(g)$ implies
\eqref{eq:unit-cost-guarantee}.
\end{proof}

Recall $\sigma=K/2^{13}$ from \cref{sec:2}.
Taking $d=\lfloor K/1024\rfloor$ for $K\ge1024$ gives degree
$d>6\sigma-1$. By the same LP-duality argument as in
\cref{cor:3.2}, the cost bound yields a distribution for each source
$s$ of positive mass, with path marginals at most $\gamma^{|p|}x_p/x_{(s)}$.
Combining these distributions as in \eqref{eq:tree-config-from-duality}
gives the arborescence configuration solution used in the next section.

\section{Configuration rounding by partial resampling}\label{sec:4}
Suppose we choose a tree independently for each source block.
Some trees may lose too many vertices to the others. Even a single
tree can meet trees from many blocks, so redrawing every choice
involved in such a conflict could undo much of our work. We use
the partial resampling framework of Harris and Srinivasan~\cite{HS19}
to redraw only a few of these choices.

The simplest case is \emph{weighted star selection}. When the loss
at a group is too large, we redraw its choice and that of just one
other group. We first apply this rule to resource bundles, obtaining
the allocation results in \cref{sec:main-results}. For trees we combine
it with pruning. Each vertex then occurs at most $O(\log(H+1))$
times, where $H\ge1$ is the maximum path length. Assigning each
shared vertex to one of the trees gives the rounding guarantee
\[
 \frac{K}{2^{17}b}-\delta,
 \qquad b=\lceil\log_2(H+1)\rceil,
\]
where $K$ and $\delta$ are the LP degree and weight bound from
\cref{sec:2}. This works directly in general graphs with
path-dependent weights. With the unweighted single-source
construction in \cref{sec:unweighted-single-source}, it already
yields an $O(\log\log n)$-approximation for MMDA.

\subsection{Partial resampling for the Lov\'asz Local Lemma}
\label{sec:partial-resampling}
In the variable setting of the Lov\'asz Local Lemma, we seek outcomes
of independent random variables that avoid a family of bad events.
The partial resampling framework of Harris and Srinivasan~\cite{HS19}
extends the Moser--Tardos algorithm~\cite{MT10} by allowing a repair to
redraw only some of the variables involved in a bad event. This lets
us repair a conflict locally even when the event depends on many
choices. We state the form used in this paper.

Let $X_e$ be independent finite-valued variables, with
$\Pr(X_e=a)=\pi_e(a)$. An \emph{atomic set} $Y$ specifies outcomes
for a nonempty set of variables, with at most one pair $(e,a)$ for
each $e$. Write $I(Y)$ for its variable indices and $Y\subseteq\xi$
when these outcomes agree with a full assignment $\xi$.
For a bad event $\mathcal B_j$, a \emph{fractional hitting-set} specifies
the possible repairs by assigning
weights $Q_j(Y)\in[0,1]$ such that
\begin{equation}\label{eq:resampling-hitting-set}
 \sum_{Y\subseteq\xi}Q_j(Y)\ge1
 \qquad(\xi\in\mathcal B_j).
\end{equation}
Start by sampling all variables independently from their distributions
$\pi_e$. When $\mathcal B_j$ occurs, choose a compatible $Y$
with probability proportional to $Q_j(Y)$ and redraw its variables
independently from the same distributions. The set $Y$ need not itself
imply the bad event; the hitting-set condition ensures that compatible
repairs have total weight at least one whenever the event occurs.

Choose a probability inflation factor $\rho_e>1$ for each
variable $X_e$, and put
\[
 \rho_{e,a}=\rho_e\pi_e(a),\qquad
 \rho^Y=\prod_{(e,a)\in Y}\rho_{e,a},\qquad
 G_e(Q_j,\rho)=\sum_{Y:\,e\in I(Y)}Q_j(Y)\rho^Y.
\]
The \emph{activity} $G_e(Q_j,\rho)$ sums the weights of repairs for
$\mathcal B_j$ that involve $X_e$, multiplied by their inflated
probabilities. The theorem below bounds resampling steps through
the total activity at each variable.

\begin{samepage}
\begin{theorem}[Common-variable case of partial resampling;
  {\cite[Theorem~3.8]{HS19}}]\label{thm:2.5}
Let $Q_j$ be a fractional hitting-set for each $\mathcal B_j$.
Suppose all atomic sets with $Q_j(Y)>0$ contain one fixed variable,
which may depend on $j$. If
\begin{equation}\label{eq:2.7}
 \sum_jG_e(Q_j,\rho)\le\rho_e-1
 \qquad\text{for every }e,
\end{equation}
then partial resampling avoids all bad events almost surely, using
at most $\sum_e(\rho_e-1)$ expected resampling steps.
\end{theorem}
\end{samepage}

The common-variable assumption removes the correction term in the
general theorem of Harris and Srinivasan. Every repair of an
overloaded star includes its center variable. The larger repairs
used in \cref{sec:5} likewise contain a parent variable fixed by the
event. In both applications, it remains to construct the hitting
sets and bound their activities.

\subsection{Weighted star selection}\label{sec:4.1}
Suppose each of $r$ groups has a distribution over possible outcomes.
Write $q(A,B)$ for the loss charged to outcome $A$ when outcome $B$
from another group is also selected. Our goal is to choose one
outcome per group with total outgoing loss below a threshold
$\theta>0$. The conflicts incident to a group form a weighted star.
We repair an overloaded star by redrawing its center and one neighbor.

The same two-variable hitting-set idea appears in the star-avoiding
transversal argument of Harris and Srinivasan~\cite[proof of Theorem~6.3]{HS19}.
Here we use directed losses and arbitrary outcome distributions.

\begin{lemma}[Weighted star selection]\label{lem:4.1}
Let $X_1,\ldots,X_r$ be independent finite-valued variables, and let
$q(A,B)\ge0$ be a directed loss between outcomes of different
variables. If, for some $\theta>0$,
\begin{equation}\label{eq:4.1}
 \sum_{j\ne i}\E[q(X_i,X_j)+q(X_j,X_i)]<\theta/4
 \qquad\text{for every }i,
\end{equation}
then one can find outcomes satisfying
$\sum_{j\ne i}q(X_i,X_j)<\theta$ for every $i$, using at most $r$
expected resampling steps. The algorithm takes expected polynomial
time if current losses can be computed in polynomial time and fresh
samples have uniformly bounded expected polynomial cost.
\end{lemma}

The hypothesis averages both directions of loss because a repair may
redraw a group either as the overloaded center or as its neighbor.
The conclusion bounds each chosen outcome's outgoing loss, which will
pay for its deletions. Only the expected weight of conflicts matters;
an outcome may conflict with many other groups.

\begin{proof}
For each group $i$, let
\[
 \mathcal B_i=\left\{\sum_{j\ne i}q(X_i,X_j)\ge\theta\right\}.
\]
For outcomes $A$ of variable $i$ and $B$ of variable $j\ne i$, give
the atomic set $Y=\{(i,A),(j,B)\}$ weight
\[
 Q_i(Y)=\min\{1,q(A,B)/\theta\},
\]
and give all other sets weight zero. If $\mathcal B_i$ holds, the
compatible uncapped weights sum to at least one. Capping them at one
preserves this lower bound, so $Q_i$ is a fractional hitting-set.
Every positive-weight set contains $X_i$.

Set the inflation factor $\rho_i=2$ for each variable. Each atomic
set specifies two variables, so its
inflated probability is four times its original probability. At
variable $i$, repairs for $\mathcal B_i$ contribute outgoing losses,
and repairs for the other events contribute incoming losses. Hence
\[
 \sum_hG_i(Q_h,\rho)
 \le\frac4\theta\sum_{j\ne i}
       \E[q(X_i,X_j)+q(X_j,X_i)]<1.
\]
\Cref{thm:2.5} therefore gives at most $\sum_i(2-1)=r$ expected
resampling steps.

To carry out a repair, choose a violated group $i$, choose $j\ne i$
with probability proportional to
$\min\{1,q(X_i,X_j)/\theta\}$, and redraw $X_i,X_j$ independently.
This samples exactly the compatible atomic sets prescribed by $Q_i$.
The computational assumptions in the statement give the expected
polynomial running time.
\end{proof}

\subsection{Resource bundles: rounding the configuration LP}\label{sec:configuration-example}
For a bundle, the loss from a conflict is simply the weight of
the resource given up. In each group we choose a bundle and then
sample a subset of it. At sampling rate $\alpha$, each sample has
weight at least $\alpha T-\delta$, while its expected loss from
conflicts is at most $\alpha^2 T$. The two factors of $\alpha$
come from the two bundles involved in a conflict.

Earlier arguments based on the Lov\'asz Local Lemma use repeated
sampling and reconstruction~\cite{Fei08,HSS11} or several levels
of sampled resource sets~\cite{BGR21}. Here we use one thinning
step in each sample and the two-group resampling rule above. This
also gives an alternative to the augmenting-tree algorithms
\cite{AFS12,PS12,AKS15,CM18,CM19,DRZ20}.

Consider groups of configurations $\mathcal C_1,\ldots,\mathcal C_r$.
Each configuration $C$ is a labelled resource bundle, with weight
$w_{Cj}\in[0,\delta]$ for each $j\in C$. The weight may depend on $C$,
as in the weighted hypergraph formulation of~\cite{BGR21}. We must
choose one configuration per group and give the chosen configurations
disjoint subsets of their resources.

\begin{samepage}
\begin{lemma}[Weighted configuration rounding]\label{lem:configuration-rounding}
Let $T>0$. Suppose $z_C,y_{Cj}\ge0$ satisfy
\begin{align}
 \sum_{C\in\mathcal C_a}z_C&=1 &&(a=1,\ldots,r),\label{eq:configuration-groups}\\
 \sum_{j\in C}w_{Cj}y_{Cj}&=Tz_C &&(C),\label{eq:configuration-values}\\
 y_{Cj}&\le z_C &&(C,\ j\in C),\label{eq:configuration-conditional}\\
 \sum_{C:\,j\in C}y_{Cj}&\le1 &&(j).\label{eq:configuration-resources}
\end{align}
In expected polynomial time, one can choose one configuration per group
and assign disjoint resource subsets so that each selected configuration
receives weight at least $T/32-\delta$.
\end{lemma}
\end{samepage}

The \emph{group-selection constraints}~\eqref{eq:configuration-groups}
make $z$ a probability distribution in each group. For $z_C>0$, the \emph{configuration-value
constraints}~\eqref{eq:configuration-values} give fractional value
$T$ conditional on choosing $C$, and the
\emph{conditional-use bounds}~\eqref{eq:configuration-conditional}
make $y_{Cj}/z_C$ a valid resource-use probability. The
\emph{resource-capacity constraints}~\eqref{eq:configuration-resources}
bound each resource's total use by one. As with the path LP, we take
the value constraints to be tight. An ordinary configuration solution
satisfies this formulation by taking
$y_{Cj}=Tz_C/\sum_{k\in C}w_{Ck}$ for each $j\in C$. We will use
the extra freedom to choose $y_{Cj}$ when applying the lemma after
clustering.

\begin{proof}
Set the sampling rate to $\alpha=1/16$ and the allowed conflict loss
to $\theta=T/32=\alpha T/2$. Each sample will have
weight at least $\alpha T-\delta$. Our choice of $\theta$ leaves
weight at least $T/32-\delta$ after conflicts are resolved.

\proofparagraph{Sampling.}
Independently in each group, choose $C$ with probability $z_C$, then round
$u_j=\alpha y_{Cj}/z_C$ to a subset $A\subseteq C$ satisfying
\begin{equation}\label{eq:configuration-sample}
 \alpha T-\delta\le\sum_{j\in A}w_{Cj}\le\alpha T,
 \qquad \Pr(j\in A\mid C)\le\alpha y_{Cj}/z_C.
\end{equation}
To obtain such a sample, repeatedly vary two fractional coordinates
of positive weight while preserving their weighted sum. Move to an
endpoint of the feasible interval, choosing the two endpoints with
probabilities that preserve each coordinate's conditional expectation.
Each step makes at least one coordinate integral. Finally, round
the remaining fractional coordinates down:
at most one has positive weight, so this loses at most $\delta$ and
does not increase any marginal. Write $X_a=(C_a,A_a)$ for
the outcome in group $a$. Summing the marginal bound and using
resource capacity at $j$ gives
\begin{equation}\label{eq:configuration-marginals}
 \sum_a\Pr(j\in A_a)
 \le\alpha\sum_{C:\,j\in C}y_{Cj}\le\alpha.
\end{equation}

\proofparagraph{Conflict charges.}
We will give each shared resource to the selected configuration that
values it most, with fixed tie-breaking. Thus each pairwise conflict
costs the smaller of the two weights. Formally, for outcomes
$X=(C,A)$ and $Y=(D,B)$
in different groups, let $q(X,Y)$ be the sum of $w_{Cj}$ over resources
$j\in A\cap B$ for which $D$ ranks above $C$ for resource $j$.
For this pair of outcomes, each shared resource is charged in exactly
one direction, so
\[
 q(X,Y)+q(Y,X)=\sum_{j\in A\cap B}\min\{w_{Cj},w_{Dj}\}.
\]
Fix an outcome $X=(C,A)$ of group $a$. For each resource in $A$, its
total probability of appearing in other groups is at most $\alpha$.
Bounding the minimum by $w_{Cj}$ therefore gives
\[
 \sum_{b\ne a}\mathbb E\bigl[q(X,X_b)+q(X_b,X)\bigr]
 \le\sum_{j\in A}w_{Cj}\sum_{b\ne a}\Pr(j\in A_b)
 \le\alpha^2T.
\]
Here we used \eqref{eq:configuration-marginals} for the other
groups and $\sum_{j\in A}w_{Cj}\le\alpha T$ for the fixed sample.
Averaging over $X$ verifies the condition of
\cref{lem:4.1}, since
$\alpha^2T=T/256<\theta/4$.

\proofparagraph{Selection and allocation.}
Apply weighted star selection, then assign each resource to the
selected configuration ranked highest for that resource. Let $A'_a$ be the subset
retained by group $a$. Every resource removed from $A_a$ is charged
to that group's outgoing loss, which is less than $\theta$.
A removed resource may contribute charges against several other groups;
this only increases the upper bound on the actual loss. Hence
\[
\begin{aligned}
 \sum_{j\in A'_a}w_{C_a j}
 &\ge \sum_{j\in A_a}w_{C_a j}
       -\sum_{b\ne a}q(X_a,X_b)\\
 &>\alpha T-\delta-\theta=T/32-\delta.
\end{aligned}
\]
By \cref{lem:4.1}, at most $r$ two-group resampling steps are needed
in expectation. Sampling and computing the losses take polynomial
time, which gives the claimed running time.
\end{proof}

\paragraph{Large and small resources.}
For the large/small allocation problem, clustering groups players
so that, after one player per block is set aside, all remaining
players can be matched to distinct large resources. The rounding
lemma chooses the players set aside and simultaneously supplies
them with disjoint small-resource bundles.

\begin{proof}[Proof of \cref{cor:large-small}]
For a feasible target $T$, compute a configuration solution with
polynomial support at a target $T'\ge c_0T$, where $c_0>0$ is an absolute
constant. The approximate-separation argument
of~\cite[full version, Appendix~B.1, proof of Theorem~2]{BGR21}
applies: it treats each player's valuation separately, so the
small-resource values may depend on the player.

Apply the fractional clustering step
of~\cite[full version, Appendix~B.2, Lemma~23]{BGR21} using the given
large/small partition. This step modifies the bipartite graph of
large-resource assignments and the configuration masses, leaving the
surviving small-resource bundles intact, with value at least $T'$.
It does not use the later configuration splitting and sampling steps of
that reduction, so it requires no bound on a small resource's value
relative to $T'$. The resulting small-resource configuration masses
$x_C$ satisfy resource capacities, and the relevant players are
partitioned into blocks. In each block $a$, the total configuration
mass is
\[
 M_a=\sum_{C\in\mathcal C_a}x_C\ge\tfrac12.
\]
Choosing any one player per block leaves all other players matchable
to large resources.

Normalizing each block's configuration mass to one can increase
resource use by a factor of at most two, since $M_a\ge1/2$.
We compensate by halving the target for the small-resource
bundles.
For a configuration $C$ belonging to player $i$, write
$v_i(C)=\sum_{j\in C}v_{ij}$ and set
\[
 z_C=\frac{x_C}{M_a},\qquad
 y_{Cj}=\frac{T'}{2v_i(C)}z_C\quad(j\in C).
\]
These satisfy group selection and have weighted value $T'z_C/2$.
Since $v_i(C)\ge T'$ and $M_a\ge1/2$, we have
$y_{Cj}\le z_C$ and $y_{Cj}\le x_C$, so conditional use and resource
capacities also hold. Apply \cref{lem:configuration-rounding} with
target $T'/2$ and weights $w_{Cj}=v_{ij}$. It selects one player in
each block and gives these players disjoint small-resource bundles,
each of value at least
$T'/64-\delta\ge c_0T/64-\delta$. Match the remaining players to
large resources. All steps take expected polynomial time, and
$C=64/c_0$ gives the claimed bound.
\end{proof}

\paragraph{Restricted submodular Santa Claus.}
Configuration-dependent weights also give
\cref{thm:restricted-submodular}. The reduction of Bamas, Garg, and
Rohwedder~\cite{BGR21} assigns resource weights using marginal values
in a fixed order. By submodularity, the sum of the marginal
values over any subset $A\subseteq C$ is at most $f(A)$. Thus,
after normalizing the weights in $C$ to sum to one, we have
$\sum_{j\in A}w_{Cj}\le f(A)/f(C)$.

\begin{proof}[Proof of \cref{thm:restricted-submodular}]
Apply the reduction of~\cite[Section~2, Theorem~2 and
Lemmas~3--4]{BGR21} with approximation parameter $64$.
Each group consists of $\ell$ configurations and each resource
occurs in at most $\ell$ configurations. After the normalization
above, every weight is at most $1/(20\cdot64)=1/1280$.
Setting $z_C=y_{Cj}=1/\ell$ gives a feasible solution to
\eqref{eq:configuration-groups}--\eqref{eq:configuration-resources}
with bundle-value target $T=1$ and weight bound $\delta=1/1280$.
By \cref{lem:configuration-rounding}, each selected configuration
receives weight at least $1/32-1/1280>1/64$.
This is a $64$-relaxed perfect matching in their terminology, which
their reduction converts into a constant-factor approximation in
expected polynomial time.
\end{proof}

The additive case recovers a constant-factor approximation for
classical restricted Santa Claus.

\subsection{From resource conflicts to tree conflicts}\label{sec:tree-conflicts}
For MMDA and GMMDA, the configurations are rooted trees and their
conflicts are shared vertices. Removing a shared resource from a
bundle loses just its weight; removing a vertex from a tree also
removes its descendants and may leave its parent with too few
children. We need charges that account for this propagation before
we can apply weighted star selection.

Recall the shared parameters from \cref{sec:2}: $K$ is the path-LP
degree, $\delta$ bounds the path weights, $\sigma=K/2^{13}$ is
the degree scale, and $\gamma=2^{-9}$ is the depth discount.
Let $\lambda$ be a feasible solution of the arborescence
configuration LP~\eqref{eq:arborescence-configuration-lp} associated
with $x$. The candidates and their marginals satisfy
\begin{equation}\label{eq:multisource-candidates}
 \val(T(C))>6\sigma-\delta,
 \qquad
 \sum_{C:\,p\in T(C)}\lambda_C\le\gamma^{|p|}x_p
 \quad(|p|>0).
\end{equation}
For unit weights, the construction in
\cref{sec:unweighted-single-source} supplies these distributions. For general weights, their construction
uses the single-source guarantee proved in \cref{sec:3}. The selection
argument below uses the path-LP solution $x$, the bounds
\eqref{eq:multisource-candidates}, and the block-selection constraints.

We first remove collisions between paths at comparable depths.
Call a family \emph{dyadically sparse} if, for every graph vertex and
every depth interval $[2^j,2^{j+1})$, at most one path in that interval
ends at the vertex. Recall that $\varepsilon=\delta/\sigma$ bounds
the path weights in units of $\sigma$.

\begin{theorem}[Sparse tree selection]\label{thm:4.2}
Given a feasible arborescence configuration solution as above with
$\varepsilon\le1/16$, an expected polynomial-time algorithm chooses
one source and one candidate tree in each block and prunes them to a
dyadically sparse family of value greater than $5\sigma-\delta$.
The family can be trimmed to exact working value $D=4\sigma$, using
positive weights no larger than the original ones.
\end{theorem}

To prove this theorem, we assign each possible removal a charge
whose total controls the degree lost in pruning. Among occurrences of a vertex in the same depth interval,
we keep the one with the largest charge and mark the others for
deletion, just as we kept the highest-value copy of a resource.

Bamas and Rohwedder~\cite[full version, Section~5]{BR23} reduce the
multisource problem to a single-source construction using a Haxell-type
augmenting-tree argument for layered instances. Their full algorithm
handles general graphs through a layered representation. Given the
candidate distributions, weighted star selection works directly with
paths in the original graph, allows path-dependent weights, and runs
in expected polynomial time in the supplied representation. The
output need only have small congestion, which the final assignment
step will resolve.

\paragraph{Path products.}
The charge for a deletion must measure its effect on each ancestor.
In \cref{sec:unweighted-single-source}, we used a factor that decreases
with depth; for weighted degree, the charge also depends on the
intervening edge weights. Fix a scale $c>0$ for the degree loss we
allow. For $u\preceq z$, define the \emph{path product}
at scale $c$ by
\begin{equation}\label{eq:path-product}
 P_u^c(z)=\prod_{u\prec q\preceq z}\frac{w_q}{c},
 \qquad P_u^c(u)=1.
\end{equation}
With unit weights and $z$ at distance $h$ below $u$, this is
$c^{-h}$, recovering the depth factor used in the unweighted case.
With general weights, each step contributes $w_q/c$ instead of
$1/c$. The product measures the contribution of a mark at $z$ to
the pruning potential at $u$: start with charge one at $z$ and
multiply by $w_q/c$ each time the charge passes from a child $q$ to
its parent.

\paragraph{The potential of blocked descendants.}
Let $F$ be a path forest, and mark a set $B\subseteq F$ of paths
that must be removed. Define their \emph{blocking potential} at $u$ by
\begin{equation}\label{eq:2.4}
 \Phi_c(u)=\sum_{z\in B\cap\Paths_F(u)}P_u^c(z).
\end{equation}
This sums the contributions of the marked descendants, including
$u$ itself if it is marked. In \cref{sec:unweighted-single-source},
each blocked path contributed its depth discount times its
normalized LP mass $x_z/x_u$. Here we measure removals from an
actual path forest, so each marked occurrence contributes one
copy of its path product.

Splitting the marked paths according to the first child below $u$
gives the \emph{potential recursion}
\begin{equation}\label{eq:pruning-potential-recursion}
 \Phi_c(u)=\ind_{\{u\in B\}}
       +\frac1c\sum_{q\in\Ch_F(u)}w_q\Phi_c(q).
\end{equation}
As in \eqref{eq:unit-potential-recursion}, children with potential
at least one contribute at least their own mass to the sum; here
that mass is edge weight. Thus an unmarked parent with potential
below one can lose all children with potential at least one at a
degree cost of less than $c$.

The following weighted version of the bottom-up pruning
argument of Bamas and Rohwedder~\cite[full version, Section~2.4 and
Lemma~24]{BR23} applies this observation throughout the forest.

\begin{samepage}
\begin{lemma}[Basic pruning]\label{lem:2.1}
Let $F$, $B$, and $\Phi_c$ be as above.
If $\Phi_c(s)<1$ at every root, deleting the paths with potential at least
one and retaining the root-reachable part removes all marks and loses less
than $c$ in weighted out-degree at each retained parent. At a retained
parent $u$, the total weight of deleted children in any designated
set $X_u\subseteq\Ch_F(u)$ is also less than $c$.
\end{lemma}
\end{samepage}

\begin{proof}
Every root survives, since its potential is less than one. Every
mark is removed, since it contributes the empty product one to its
own potential. We only need to bound the degree lost at a retained
parent $u$, which is necessarily unmarked.

The potential recursion~\eqref{eq:pruning-potential-recursion} gives
\[
 \sum_{q\in\Ch_F(u)}w_q\Phi_c(q)=c\Phi_c(u).
\]
Every child deleted by the potential test contributes at least its
own weight to the left side, while $c\Phi_c(u)<c$. This bounds the
degree loss, also when the sum is restricted to $X_u$. Retaining only
the root-reachable part causes no further loss at a retained parent,
since each of its surviving children remains reachable.
\end{proof}

\paragraph{Separating collisions by depth.}
The pruning lemma reduces our task to keeping the total charge
below one at each root. We group collisions by depth interval
$[2^j,2^{j+1})$: the decay in the path marginals will
outweigh the expected pruning charge within an interval. The
resulting family uses each graph vertex at most once per interval;
the final assignment step will resolve collisions between intervals.

For the sparse-tree construction, the pruning scale is $c=\sigma$:
we allow a loss of less than $\sigma$ in degree. Write
\[
 P_u(z)=P_u^\sigma(z),
 \qquad \Omega(p)=P_{(s(p))}(p).
\]
Thus $\Omega(p)$ is the increase in the source's potential when $p$
is marked. To estimate the expected total charge, apply the
depth-mass bound~\eqref{eq:depth-mass-bound} below $u$ at depth $h$,
with weights divided by $\sigma$:
\begin{equation}\label{eq:multisource-product-sum}
 \frac1{x_u}\sum_{p\in\Desc_h(u)}x_pP_u(p)\le(2^{13})^h.
\end{equation}
Here $K/\sigma=2^{13}$.

\subsection{Selecting a sparse family}\label{sec:4.2}
We now prove \cref{thm:4.2}. Recall that each candidate has degree
greater than $6\sigma-\delta$ and $\varepsilon=\delta/\sigma\le1/16$.
We use weighted star selection with loss threshold $\theta=1$ and
basic pruning at scale $c=\sigma$. Thus a charge below one at each
root will give the desired degree greater than $5\sigma-\delta$.

\begin{proof}[Proof of \cref{thm:4.2}]
We choose one candidate per block and mark all but one occurrence
of each vertex in each depth interval. We will bound the total charge
of these marks by the outgoing loss in weighted star selection.

\proofparagraph{Pruning charges.}
For each source block, independently sample
\begin{equation}\label{eq:4.2}
  \mathbb P(X_i=C)=\lambda_C
  \qquad(C\in\mathcal C_i).
\end{equation}
This is a probability distribution by the block-selection
constraints~\eqref{eq:tree-config-blocks}. For a nonroot path $p$, put
\[
  \jmath(p)=\lfloor\log_2|p|\rfloor.
\]
Thus $\jmath(p)$ identifies the depth interval of $p$. As for resource
bundles, we resolve a pairwise conflict by removing the occurrence
with the smaller charge. Rank nonroot paths by decreasing $\Omega$, with fixed
tie-breaking, and write $t\triangleleft p$ when $t$ ranks higher.
For configurations $A,B$ from different blocks, charge $A$ by
\begin{equation}\label{eq:4.3}
  q(A,B)=
  \sum_{\substack{p\in T(A),\ t\in T(B),\ |p|,|t|>0:\ \pathend(p)=\pathend(t)\\
                  \jmath(p)=\jmath(t),\ t\triangleleft p}}\Omega(p).
\end{equation}
Each colliding pair contributes $\min\{\Omega(p),\Omega(t)\}$ to
$q(A,B)+q(B,A)$. We will show that these two-way charges have small
expectation, as required by weighted star selection.

\proofparagraph{Expected loss.}
Fix a block $i$ and an interval $[m,2m)$, where $m$ is a power of two.
We combine two estimates: how often other blocks use a given vertex,
and how much pruning charge the tree chosen for $i$ contributes.
For the first, the path marginals bound the expected number of
competing occurrences at $v\notin S$ by
\begin{equation}\label{eq:4.4}
  \sum_{\substack{t:\ s(t)\notin B_i,\ \pathend(t)=v\\m\le|t|<2m}}
  \gamma^{|t|}x_t\le\gamma^m.
\end{equation}
Indeed, $\gamma^{|t|}\le\gamma^m$ on this interval, and global packing
at $v$ bounds the remaining sum by one.

For the second estimate, average the total charge at depth $h$ over
the configuration chosen for block $i$:
\begin{equation}\label{eq:4.5}
 \begin{aligned}
  \E_{C\sim\lambda_i}\sum_{\substack{p\in T(C):\\|p|=h}}\Omega(p)
  &\le\gamma^h\sum_{s\in B_i}\sum_{p\in\Desc_h((s))}x_pP_{(s)}(p)\\
  &\le(\gamma 2^{13})^h\sum_{s\in B_i}z_s=16^h,
 \end{aligned}
\end{equation}
where $\lambda_i$ is the distribution on $\mathcal C_i$. The first
inequality uses the path-marginal bounds. The second uses the
depth-mass bound~\eqref{eq:multisource-product-sum} below each $(s)$ at
depth $h$, and the equality uses source selection in $B_i$.
Although this bound grows with depth, the competing occurrences
become rarer. The resampling criterion needs only these averages
over candidates.

For a path $p$ from block $i$, each pairwise charge is at most
$\Omega(p)$, regardless of which tree pays it. Independence between
blocks therefore lets us multiply the two estimates. Since
$h<2m$, the decay $\gamma^m$ dominates the growth $16^h$:
\begin{equation}\label{eq:4.6}
\begin{aligned}
  \sum_{j\ne i}\E\bigl[q(X_i,X_j)+q(X_j,X_i)\bigr]
  &\le\sum_{\substack{m\\\text{dyadic}}}\gamma^m
       \sum_{h=m}^{2m-1}\E_{C\sim\lambda_i}
             \sum_{\substack{p\in T(C)\\|p|=h}}\Omega(p)\\
  &\le\sum_{\substack{m\\\text{dyadic}}}\gamma^m\sum_{h=m}^{2m-1}16^h\\
  &<\frac1{15}\sum_{m\ge1}(256\gamma)^m=\frac1{15}<\frac14.
\end{aligned}
\end{equation}
Here the sum of $16^h$ over $m\le h<2m$ is less than $256^m/15$,
and $256\gamma=1/2$.

\proofparagraph{Selection and pruning.}
Apply \cref{lem:4.1} with $\theta=1$. It gives chosen configurations
with outgoing loss $L_i=\sum_{j\ne i}q(X_i,X_j)<1$ in each block.
For each vertex and depth interval, keep its highest-ranked selected
path and mark the others. Each candidate is collision-free, so every
mark has a higher-ranked competitor in another tree. Its pruning
charge is therefore included in its own tree's outgoing loss.
Writing $M_i$ for the marks in the tree rooted at $s_i$, we obtain
\begin{equation}\label{eq:4.7}
  \sum_{z\in M_i}P_{(s_i)}(z)\le L_i<1.
\end{equation}
Basic pruning now removes every mark while preserving every root
and losing less than $\sigma$ in degree at each retained parent.
The remaining family is dyadically sparse and has value greater
than $5\sigma-\delta$.

For the later congestion-reduction argument, trim to working degree
$D=4\sigma$: keep children until their total weight reaches $D$,
reduce the last weight if needed, and discard the rest.
Retain the root-reachable part. For unit weights and integral
$D$, simply keep $D$ children.

All losses and potentials are computable in polynomial time.
\end{proof}

\subsection{Rounding with a logarithmic loss in height}\label{sec:logarithmic-rounding}
Only collisions between different depth intervals remain. There are
$O(\log(H+1))$ intervals, so we can finish by dividing each vertex's
capacity among its remaining occurrences and rounding these shares.
This is the only step that loses a logarithmic factor.

\begin{samepage}
\begin{theorem}[Rounding with a logarithmic loss in height]
\label{thm:logheight-rounding}
Let $H\ge1$ be the maximum path length and
$b=\lceil\log_2(H+1)\rceil$. A feasible degree-$K$ solution
to the path LP with path weights at most $\delta$ can be rounded
in expected polynomial time to value at least $K/(2^{17}b)-\delta$,
whenever this bound is positive. With unit
weights, degree at least $d$ is obtained whenever $K\ge2^{17}bd$,
for any integer $d\ge1$.
\end{theorem}
\end{samepage}

For a set $A$ of paths, define its \emph{congestion} by
\[
 \operatorname{cong}(A)=\max_{v\notin S}
 \bigl|\{p\in A:|p|>0,\ \pathend(p)=v\}\bigr|,
\]
with maximum zero if $A$ is empty. Dyadic sparsity gives congestion at most
$b$. Each parent can therefore receive a $1/b$ share of each of its
child vertices. The next lemma rounds these shares while losing at
most one edge weight at each parent. In its general form, $D$ is
the degree before assignment and $C$ is a congestion bound; here
we will use $C=b$.

\begin{lemma}[Assignment]\label{lem:2.4}
Suppose $y_{uv}\ge0$, $\sum_u y_{uv}\le1$ for every resource $v$, and
$w_{uv}\in[0,\delta]$. In polynomial time, one can assign each resource to
at most one player so that player $u$ receives weight at least
$\sum_v w_{uv}y_{uv}-\delta$. Consequently, a source-rooted path forest
of value at least $D$ and congestion at most $C\ge1$ contains a family of
vertex-disjoint arborescences with the same roots and value at least $D/C-\delta$,
whenever this bound is positive. For unit weights,
the degree guarantee is $\lfloor D/C\rfloor$ whenever this integer is positive.
\end{lemma}

\begin{proof}
Apply the ordered-slot construction of Shmoys and
Tardos~\cite[Section~2]{ST93}, filling each player's last slot with
private zero-weight resources. Since resources are ordered by
decreasing weight, the resource matched to a slot has weight at
least the fractional weight in the next slot. Thus the loss is at
most the first slot's weight, which is at most $\delta$.

Treat nonterminal paths as players and graph vertices outside $S$ as
resources. Give each parent a $1/C$ share of every child vertex.
Since a graph vertex occurs at most $C$ times, its total assigned
share is at most one. Each parent receives fractional weight at least
$D/C$, so rounding gives it weight at least $D/C-\delta$.
Retain the source-reachable paths. Every graph vertex is assigned
at most once, and each retained parent keeps its assigned children,
giving vertex-disjoint arborescences. For unit weights, integral
bipartite flow meets demand $\lfloor D/C\rfloor$ without the
additive loss.
\end{proof}

\begin{proof}[Proof of \cref{thm:logheight-rounding}]
\proofparagraph{General weights.}
The claimed bound is positive only if
$\varepsilon=\delta/\sigma<1/16$, since $\sigma=K/2^{13}$ and
$b\ge1$. Form the configuration solution
\eqref{eq:tree-config-from-duality} using \cref{cor:3.2}, choose a
sparse family, and apply \cref{lem:2.4}. The resulting value is
greater than
\[
 \frac{5K/2^{13}-\delta}{b}-\delta
 \ge \frac{K}{2^{17}b}-\delta.
\]
The last inequality follows from $K>2^{17}b\delta$.

\proofparagraph{Unit weights.}
We may assume $K=2^{17}bd$. Then
$\sigma=16bd$ and the unweighted single-source construction supplies
the candidates in \eqref{eq:multisource-candidates}. Sparse selection
can retain exactly $4\sigma=64bd$ children per nonterminal path.
Integral assignment then gives $64d$ children at every retained
parent, and in particular at least $d$. All steps take expected
polynomial time in the explicit input size.
\end{proof}

\begin{corollary}\label{cor:loglog-graphs}
MMDA and unweighted GMMDA admit an $O(\log\log n)$-approximation in
expected $n^{O(\log n)}$ time using single-source greedy rounding,
weighted star selection, and assignment.
\end{corollary}

\begin{proof}
Let $\Delta$ be the positive finite optimum. The degree-one flow
algorithm handles $\Delta=1$. For $\Delta\ge2$,
\cref{lem:weighted-height} retains degree $\Delta-1\ge\Delta/2$
with height $H=O(\log n)$, so $b=O(\log\log n)$. Searching over
integer LP targets finds a feasible $K\ge\Delta/2$. Combine the
unit-weight statement of \cref{thm:logheight-rounding} with the
degree-one flow construction in \cref{sec:graph-consequences} to obtain degree at least
\[
 \max\left\{1,\left\lfloor\frac{\Delta}{2^{18}b}\right\rfloor\right\}
 \ge\frac{\Delta}{2^{19}b}.\qedhere
\]
\end{proof}

The loss of a factor $b$ comes entirely from sharing a vertex
among its occurrences in different depth intervals. We next show
how to reduce the number of these occurrences to a constant before
applying \cref{lem:2.4}.

\begin{samepage}
\section{Multiscale congestion reduction}\label{sec:5}

We now remove the logarithmic loss in \cref{thm:logheight-rounding}.
We start with the same trees as in \cref{sec:4}, just before the
assignment step.

\begin{repeatedtheorem}{thm:tree-config-rounding}{Arborescence configuration rounding, restated}
Let $x$ be a feasible degree-$K$ path-LP solution with path weights
at most $\delta$. Given a feasible solution to the associated
arborescence configuration LP, with its positive-mass configurations
listed, an algorithm chooses one configuration per block and returns
vertex-disjoint subtrees of the chosen arborescences with the same
roots and value at least
\[
 K/2^{17}-\delta,
\]
whenever this bound is positive. The running time is expected
polynomial in the size of the path collection, $x$, and the listed
configurations.
\end{repeatedtheorem}
\end{samepage}

Write $\sigma=K/2^{13}$, so the target value is $\sigma/16-\delta$.
Sparse selection in \cref{sec:4} gives one pruned candidate per
block, with each graph vertex occurring at most once in each dyadic
depth interval. A vertex may still occur in
$O(\log(H+1))$ different trees, where $H$ is the maximum path length.
We will reduce this number to a constant while retaining a
constant fraction of the degree, up to an additive loss depending
on $\delta$.

\paragraph{The result for a sparse family.}
Once the trees have been selected, the LP no longer enters the
argument. We therefore state the remaining task for a dyadically
sparse family of degree $D$, then apply the result with $D=4\sigma$
as supplied by \cref{thm:4.2}.

\begin{corollary}[Rounding a sparse family]\label{cor:6.1}
Let $F_0$ be a dyadically sparse family of collision-free path trees
rooted at distinct sources, of value at least $D>0$, and with path
weights at most $\delta$.
In expected polynomial time, one can find a vertex-disjoint family of
rooted subtrees of value at least
\begin{equation}\label{eq:6.1}
  \frac{3D}{176}-\frac{45\delta}{44},
\end{equation}
whenever this bound is positive. Each output tree is contained in its
corresponding input tree.
\end{corollary}

\paragraph{Plan of the proof.}
The main difficulty is to reduce congestion over several stages
while paying only one constant loss in degree. We fix two balanced
halves at each parent and defer all pruning until the stages are
complete.
\begin{enumerate}[leftmargin=*,itemsep=\smallskipamount]
\item \emph{Choose one balanced half at each parent.}
Partition each child set into two parts of nearly equal weight, and
use a fair bit to choose a part. Resampling changes which part is
chosen; it does not halve the child set again. Each stage fixes the
bits in one depth class, and different stages use disjoint classes.
\item \emph{Test paths and mark excess occurrences.}
In a stage of period $m$, the fresh bits occur every $m$ edges.
We test each sufficiently long path on a window containing
many of these bits. A path that fails its test cannot survive the
chosen halves. Among the passing paths to each vertex, we mark all
but $O(m)$ for deletion. Dyadic sparsity already bounds the number
of short paths. We use partial resampling to control the cost of
the marks. The stage reduces congestion from at most $2^{4m}$ to
$O(m)$, allowing the periods to decrease by factors of two until
$m=2$ gives congestion at most $22$.
\item \emph{Prune once and assign the remaining vertices.}
Charge each mark to the start of its test window. This prefix lies
in the current depth class, so each parent receives charges in only
one stage. The local pruning lemma therefore removes all marks
together with one constant degree loss. The assignment lemma then
resolves the remaining congestion of $22$.
\end{enumerate}

\subsection{Pruning with local charges}\label{sec:local-pruning}
In \cref{lem:2.1} we charged every marked path to the root of
its tree. This was convenient when we chose a whole tree at a
time. Here a single stage makes choices at many different parents.
We can control the cost of the marks near the choices that gave
rise to them, but their total contribution at the root may be large.

We therefore assign each mark $z$ to a proper ancestor $a(z)$ and
stop propagating its charge when it reaches $a(z)$. At a path $u$
we distinguish the charge $b_c(u)$ assigned to $u$ from the
potential $e_c(u)$ passing through $u$ on its way to a proper
ancestor. The latter determines whether we delete $u$. Both
quantities enter the bound on the weight of the children it loses.
Recall the path product $P_u^c(z)$ from \eqref{eq:path-product}.

\begin{lemma}[Pruning with local charges]\label{lem:2.2}
Let $B$ be a set of marked nonroot paths in a path forest $F$, and assign
each $z\in B$ to a proper ancestor $a(z)$. For $c>0$, define
\begin{equation}\label{eq:2.5}
 b_c(u)=\sum_{\substack{z\in B:\ a(z)=u}}P_u^c(z),\qquad
 e_c(u)=\sum_{\substack{z\in B:\ u\preceq z\\a(z)\prec u}}P_u^c(z).
\end{equation}
Suppose $b_c(u)\le A_u$ at each parent. Delete the paths with
$e_c(u)\ge1$ and keep the root-reachable part. This preserves all
roots, removes all marks, and loses less than $c(1+A_u)$ in weighted
out-degree at each retained parent $u$. The same loss bound holds
within any given child sets.
\end{lemma}

\begin{proof}
Every root has inherited potential zero, since it has no proper
ancestor. Every mark $z$ contributes the empty product one to
$e_c(z)$, so the threshold removes all marks and preserves all roots.

It remains to bound the lost child weight. At an unmarked parent $u$,
each term in $e_c(u)+b_c(u)$ comes from a mark strictly below $u$.
Splitting these terms according to the first child on the path to
the mark gives
\begin{equation}\label{eq:2.6}
 \sum_{q\in\Ch_F(u)}w_qe_c(q)=c\bigl(e_c(u)+b_c(u)\bigr).
\end{equation}
Here the factor $w_q/c$ transfers the contribution at $q$ to $u$.
Every child removed by the threshold has $e_c(q)\ge1$. Thus at a
retained parent $u$ the total weight of such children is at most
\[
 \sum_{q\in\Ch_F(u)}w_qe_c(q)
 =c\bigl(e_c(u)+b_c(u)\bigr)<c(1+A_u).
\]
A child that passes the threshold remains reachable whenever its
parent does. Taking the root-reachable part therefore causes no
further loss at a retained parent. Restricting the nonnegative sum
to any given child set preserves the bound.
\end{proof}

For selected child sets $X_u$, write $\Reach(X)$ for the paths
reachable from the roots using these choices. The last part of the
lemma lets us apply the same pruning rule within $\Reach(X)$.
We compute the potentials in the original forest even when we
restrict the pruning to these child sets.

\begin{remark}[Local charges and height]\label{rem:2.3}
In a complete $b$-ary unit-weight tree, mark $c$ children of every
parent at depth $h$, where $1\le c<b$ are integers, and assign each
mark to its parent. Every charged parent has $b_c(u)=1$, whereas
propagating all these marks to the root gives potential $(b/c)^h$.
In particular, the local bound is independent of the height.
\end{remark}

\subsection{The congestion bound}\label{sec:congestion-bound}
For \cref{cor:6.1}, we trim the trees and reduce the last retained
weight at each parent if needed to make every nonterminal degree
exactly $D$. This gives both bounds we need: degree
at most $D$ controls the tree depth-mass estimate in the activity
bound~\eqref{eq:5.15}, while degree at least $D$ ensures that balanced
half-selection retains weight at least $(D-\delta)/2$
by \cref{lem:5.1}. We restore the original weights at the end, which
can only increase the output value.
The congestion argument itself only uses the upper bound. Thus, for
now, let $F_0$ be a dyadically sparse
family of collision-free path trees rooted at distinct sources,
with weighted out-degree at most $D>0$ and individual path weights
at most $\delta$. Set
\begin{equation}\label{eq:5.1}
  c=D/16.
\end{equation}
The degree bound, pruning scale, and path weights stay fixed
throughout the stages. All path products below use this scale:
$P_u^c(z)=\prod_{u\prec q\preceq z}(w_q/c)$.
Following the top-down sampling and bottom-up pruning approach of
Bamas and Rohwedder~\cite[full version, Section~3]{BR23}, we choose
children first and prune afterward. Here the bad events control
the local charges, so the pruning loss remains bounded when the
marks from all stages are combined.

\begin{lemma}[Balanced half-selection]\label{lem:5.1}
A child set of weight $W$, with individual weights at most $\delta$,
can be partitioned into $L\mathbin{\dot\cup}R$ with
$|w(L)-w(R)|\le\delta$. Choosing one part by a fair bit gives
\begin{equation}\label{eq:5.2}
  (W-\delta)/2\le w(X)\le(W+\delta)/2,\qquad \mathbb P(q\in X)=1/2.
\end{equation}
For an even number of unit-weight children, both parts contain
exactly half of them.
\end{lemma}

\begin{proof}
Put each child in a currently lighter part. If the current imbalance
is $d\le\delta$, adding a child of weight $w_q\le\delta$ changes it
to $|d-w_q|\le\delta$. This proves the weight bound. Each child
belongs to exactly one part, so it is selected with probability
$1/2$.
\end{proof}

Fix such a partition at every nonterminal path $u$. Let an independent
fair bit $X_u$ choose one part; we also write $X_u$ for the selected
child set. Either outcome retains about half the child weight. A path
lies in $\Reach(X)$ exactly when every choice along it retains the next
edge. The following theorem chooses these halves and marks the
remaining conflicts so that one final pruning step controls the
degree loss.

\begin{theorem}[Congestion reduction]\label{thm:5.2}
For the family $F_0$ with weighted out-degree at most $D$ and scale
$c=D/16$ above, an expected polynomial-time algorithm chooses the
parts $X_u$ and a set $B$ of marked nonroot paths, and assigns
each mark $z$ to a proper ancestor $a(z)$, such that
\begin{equation}\label{eq:5.3}
  b_c(u)=\sum_{\substack{z\in B:\\a(z)=u}}P_u^c(z)\le1
  \qquad\text{for every parent }u,
\end{equation}
and
\begin{equation}\label{eq:5.4}
  \operatorname{cong}\bigl(\Reach(X)\setminus B\bigr)\le22.
\end{equation}
\end{theorem}

The charge bound lets us apply \cref{lem:2.2} once to all the
marks, losing less than $2c=D/8$ in degree.
The congestion bound permits the final assignment with a factor of
$22$. The set $\Reach(X)\setminus B$ need not be prefix-closed:
removing a mark may disconnect its descendants. Pruning restores
the tree structure; assignment then resolves the intersections.
We carry out both steps in \cref{sec:6.1}.
The congestion theorem itself requires no bound on $\delta/D$.

\subsection{One resampling stage}\label{sec:5.1}

Fix a power of two $m\ge2$, the period of the current stage.
We will reduce a congestion bound $C\le2^{4m}$ to
$8m+4+2\log_2m$, with total charge at most one at each parent
used for this stage. Long paths must pass several fresh random
choices. Short paths need no tests, because dyadic sparsity already
bounds their number. The degree bound $D$, the scale $c=D/16$,
and the path weights remain fixed between stages.

\paragraph{Fresh choices.}
Stage $m$ uses the bits indexed by the depth class
\begin{equation}\label{eq:5.5}
  \mathcal H_m=\{u\in F_0\setminus\mathcal L:|u|\equiv m/2-1\pmod m\}.
\end{equation}
Along a root path, members of $\mathcal H_m$ occur every $m$
edges. The classes partition the nonterminal paths: $\mathcal H_2$
contains the even depths, $\mathcal H_4$ the depths congruent to
one modulo four, and so on. More generally, $u$ belongs to the class with
$m=2^{\nu_2(|u|+1)+1}$, where $\nu_2(t)$ is the exponent of two in
$t$. The first few depths belong to the following classes:
\begin{center}
\begin{tabular}{@{}l*{8}{c}@{}}
\toprule
Depth & $0$ & $1$ & $2$ & $3$ & $4$ & $5$ & $6$ & $7$ \\
Class & $\mathcal H_2$ & $\mathcal H_4$ & $\mathcal H_2$ &
        $\mathcal H_8$ & $\mathcal H_2$ & $\mathcal H_4$ &
        $\mathcal H_2$ & $\mathcal H_{16}$ \\
\bottomrule
\end{tabular}
\end{center}
For example, stage $m=4$ uses the choices at depths $1,5,9,\ldots$;
the intervening depths belong to other depth classes. Each stage
consults only its own class, and we use each class at most once.
Thus, even after conditioning on all earlier stages, the current
bits remain independent and fair.

\paragraph{Active paths.}
Let $\mathcal A$ be the nonroot paths still counted towards congestion.
This set is fixed at the start of the stage. We maintain the
\emph{active-set invariant}: every nonroot path outside $\mathcal A$
has been marked or has an edge rejected by a bit fixed in an earlier
stage. Thus every unmarked path that can remain root-reachable is
still active. We do not yet prune below marked paths, so
$\mathcal A$ need not be prefix-closed.

The input congestion bound is
\begin{equation}\label{eq:5.6}
  \operatorname{cong}(\mathcal A)\le C\le2^{4m}.
\end{equation}
We allow $O(m)$ long paths at each vertex and test each long
path on $O(m)$ fresh bits. As the tested parents are $m$ edges apart, the
test window has length $O(m^2)$. We use
\begin{equation}\label{eq:5.7}
\begin{aligned}
 k_m&=8m &&\text{(marking threshold at each vertex)},\\
 q_m&=32m &&\text{(number of bits in each test)},\\
 L_m&=mq_m=32m^2 &&\text{(maximum test-window length)}.
\end{aligned}
\end{equation}
\paragraph{Testing long paths.}
An active path $z$ is \emph{eligible} if it has at least $q_m$
proper ancestors in $\mathcal H_m$. Let $V_m(z)$ contain its last
$q_m$ such ancestors, and let $a_m(z)$ be the shallowest of them.
The part of the path from $a_m(z)$ to $z$ is its test window.
Only the $q_m$ parents in $V_m(z)$ are tested; the intervening
edges still contribute to the charge assigned to $a_m(z)$ below.
If the nearest tested ancestor is $r$ edges above $z$, then
$1\le r\le m$ and the window has length $(q_m-1)m+r$. Thus
\begin{equation}\label{eq:5.8}
  (q_m-1)m+1\le|z|-|a_m(z)|\le L_m.
\end{equation}
For an ancestor $u\prec z$, let $q(u,z)$ be the child of $u$
towards $z$. Define the test indicator and the charge of $z$ by
\begin{equation}\label{eq:5.9}
  O_m(z)=\prod_{u\in V_m(z)}\ind_{\{q(u,z)\in X_u\}},
  \qquad \tau_m(z)=P_{a_m(z)}^c(z).
\end{equation}
Thus $O_m(z)=1$ exactly when all tested bits retain their next edge
towards $z$. Before resampling, a fixed eligible path passes with
probability $2^{-q_m}$. Every root-reachable eligible path must
pass, although passing does not ensure reachability: the choices
outside the test window, and those from other stages, may reject it.
If $z$ is marked, we assign it to $a_m(z)$ and charge its full path
product $\tau_m(z)$. This is its contribution to the pruning
potential at the window's start, including the edges between the
tested parents.

There are two reasons for charging $z$ to the start of its window.
First, $a_m(z)$ belongs to $\mathcal H_m$, so no other stage charges
this parent. Second, its bit is part of the test. Thus all the tests
for paths charged to the same parent involve a common variable,
as required by \cref{thm:2.5}.

\paragraph{Marking excess occurrences.}
Rank the eligible paths ending at each vertex by decreasing
$\tau_m$, with fixed tie-breaking. For a tentative bit assignment
$X$, leave the first $k_m-1$ passing paths unmarked and mark the
rest. Write $B_m(X)$ for this tentative mark set. Every mark has
at least $k_m-1$ higher-ranked passing competitors, each with charge
at least as large.

This rule bounds the number of unmarked passing paths. It remains
to control the cost of the marks, which is the purpose of resampling.
For each $p\in\mathcal H_m$, define the bad event
\begin{equation}\label{eq:5.10}
  \mathcal B_p=
  \left\{X:\sum_{\substack{z\in B_m(X):\\a_m(z)=p}}\tau_m(z)>1\right\}.
\end{equation}
During resampling, $\mathcal A$, the windows, and the ranks stay
fixed; $B_m(X)$ is recomputed as the bits change. Once all bad events
are avoided, fix the bits in $\mathcal H_m$, record the marks, and
update the active set to
\begin{equation}\label{eq:5.11}
\begin{aligned}
  \mathcal A'={}&\{z\in\mathcal A:z\text{ ineligible}\}\\
  &{}\cup\{z\in\mathcal A:z\text{ eligible},\
       O_m(z)=1,\ z\notin B_m(X)\}.
\end{aligned}
\end{equation}

\begin{lemma}[One-stage reduction]\label{lem:5.3}
Under \eqref{eq:5.6}, partial resampling avoids all bad events
\eqref{eq:5.10} using at most $|\mathcal H_m|/5$ expected resampling
steps. The update satisfies
\begin{equation}\label{eq:5.12}
  \operatorname{cong}(\mathcal A')\le8m+4+2\log_2m.
\end{equation}
Every removed path is marked or has an edge on its root path rejected
by a bit fixed in this stage. Each resampling step has uniformly
bounded expected polynomial cost.
\end{lemma}

\begin{proof}
We first verify the effect of the update, assuming the bad events
have been avoided. We then construct a fractional hitting-set for
each bad event and bound its activity.

\proofparagraph{The effect of a successful stage.}
At each vertex, the update retains at most $k_m-1$ eligible paths.
Every path of length at least $L_m=mq_m$ has at least $q_m$
proper ancestors in $\mathcal H_m$: the first $q_m$ depths
$m/2-1,m/2-1+m,\ldots,m/2-1+(q_m-1)m$ are all below $L_m$.
Thus an ineligible nonroot path has depth in $[1,L_m)$.
This range consists of $\log_2L_m$ dyadic intervals, since $L_m$
is a power of two. Dyadic sparsity gives at most one occurrence
of a graph vertex in each interval. Consequently,
\[
 \operatorname{cong}(\mathcal A')
 \le (k_m-1)+\log_2L_m
 =8m+4+2\log_2m.
\]
Avoiding $\mathcal B_p$ bounds the charge assigned to $p$ by one.
Every path removed from $\mathcal A$ is marked or fails a test.
In the latter case, a bit now fixed rejects one of its edges, so
the path cannot become reachable in a later stage. The update
therefore preserves the active-set invariant. It remains to prove
that partial resampling can avoid the bad events.

\proofparagraph{A witness for a marked path.}
If a path is marked, then it and at least $k_m-1$ higher-ranked
paths at the same endpoint have passed their tests. Requiring all
these paths to pass makes the witness probability small enough to
offset its charge and the number of possible competitors. This
observation determines the resampling sets.
A \emph{congestion witness} $T$ is a set of $k_m$ eligible paths
in $\mathcal A$ ending at one graph vertex. Let $z_*(T)$ be its
least-ranked member. Assign the witness to the bad event
$\mathcal B_{a_m(z_*(T))}$ and give it weight
\[
 \theta_T=\tau_m(z_*(T))=\min_{z\in T}\tau_m(z).
\]
Let $Y_T$ specify the bit outcomes needed for every member of $T$
to pass its window test. Each input tree is collision-free, so the
members of $T$ belong to distinct trees. Bits are indexed by parent
paths, and the tests therefore use disjoint sets of variables.
In particular, $Y_T$ specifies exactly $k_mq_m$ bits, with one
required outcome for each.

If all members pass, the least-ranked member is marked because
it has enough higher-ranked competitors. The witness therefore
carries the charge of a mark it certifies. Since this is the minimum
charge among its members, we can also bound it using any member
when summing activities.

\proofparagraph{Covering a bad event.}
Different witnesses may specify the same atomic set. Combine their
weights and cap the sum at one:
\[
 Q_p(Y)=\min\left\{1,
       \sum_{\substack{T:\ a_m(z_*(T))=p\\Y_T=Y}}\theta_T\right\}.
\]
We verify the fractional hitting-set condition. For a path $z$
that passes its test, let $M_z$ be the number of higher-ranked
paths at the same endpoint that also pass. Choosing any $k_m-1$
of them gives a compatible witness whose least-ranked member is
$z$. Hence the total compatible witness weight assigned to $p$ is
\[
 \sum_{\substack{z\in\mathcal A:\ O_m(z)=1\\a_m(z)=p}}
       \tau_m(z)\binom{M_z}{k_m-1}
 \ge \sum_{\substack{z\in B_m(X)\\a_m(z)=p}}\tau_m(z),
\]
where the sums use eligible paths and the binomial coefficient is
zero when $M_z<k_m-1$. For every marked path it is at least one.
If $\mathcal B_p$ holds, the right side exceeds one. Combining
equal atomic sets and capping their weights preserves a total of
at least one: either one combined weight is at least one, or none
of them is changed by capping. Thus
\[
 \sum_{Y\subseteq X}Q_p(Y)\ge1
 \qquad\text{whenever }\mathcal B_p\text{ holds}.
\]
An individual witness need not make $\mathcal B_p$ occur; it is
the sum of these weights that covers the bad event.
Moreover, every witness assigned to $p$ tests $X_p$, the first
bit in its least-ranked member's window. All atomic sets with
$Q_p(Y)>0$ therefore contain this common variable.

\proofparagraph{The required activity bound.}
We apply the partial resampling theorem with $\rho_u=6/5$.
Each specified outcome has probability $1/2$, so its inflated
probability is $3/5$. In the notation of \cref{sec:partial-resampling},
\[
 \rho^Y=(3/5)^{|Y|},\qquad
 G_u(Q_p,\rho)=\sum_{Y:\,X_u\text{ is specified in }Y}
                         Q_p(Y)\rho^Y.
\]
With the hitting-set and common-variable conditions verified, the
remaining requirement is
$\sum_pG_u(Q_p,\rho)\le1/5$ at every bit $X_u$.

A witness uses $k_mq_m$ distinct bits, and therefore
\begin{equation}\label{eq:5.13}
 \rho^{Y_T}=(3/5)^{k_mq_m}.
\end{equation}
Each witness tests only one child at any parent. Independence
between parent bits therefore suffices, despite the correlations
between children chosen by the same bit.

\proofparagraph{Witnesses using a fixed bit.}
Fix $u\in\mathcal H_m$. A witness using $X_u$ has exactly one
member $z$ in $u$'s tree, with $u\in V_m(z)$. Its coefficient
satisfies $\theta_T\le\tau_m(z)$, even when its least-ranked
member belongs to a different tree. Once $z$ is fixed, the congestion
bound gives at most $C^{k_m-1}$ choices for the other members.
Each witness determines this $z$ uniquely, so no additional factor
$k_m$ is needed.

The contribution of these witnesses to the activity is thus bounded by
the total charge of windows containing $u$, multiplied by
$C^{k_m-1}(3/5)^{k_mq_m}$. We next bound that total charge using
the weighted degree of the input tree.

\proofparagraph{The total window charge through one parent.}
A window containing the fixed parent $u$ starts at the ancestor
$a$ that is $jm$ edges above $u$, for some
$0\le j<q_m$. If its endpoint $z$ is $h$ edges below $u$, the
window-length bounds give
\[
 (q_m-1-j)m+1\le h\le(q_m-j)m.
\]
Split its charge at $u$:
\[
 \tau_m(z)=P_a^c(u)P_u^c(z).
\]
Every edge has weight at most $D$, and $c=D/16$, so the first
factor is at most $16^{jm}$. For the second, the tree depth-mass
bound below $u$ at depth $h$ gives
\[
 \sum_{z\in\Desc_h^{F_0}(u)}P_u^c(z)\le(D/c)^h=16^h.
\]
We may sum over the whole input tree, including paths that are no
longer active. This can only increase the bound. For a fixed start
position $j$, the resulting charge is at most
\[
 16^{jm}\sum_{h=(q_m-1-j)m+1}^{(q_m-j)m}16^h
 <\frac{16}{15}\,16^{jm+(q_m-j)m}
 =\frac{16}{15}\,16^{L_m}.
\]
There are at most $q_m$ start positions. Summing over them gives
\begin{equation}\label{eq:5.14}
 \sum_{z:\ u\in V_m(z)}\tau_m(z)
 <2q_m16^{L_m}.
\end{equation}
This uses the weighted degree bound even when a parent has many
children with small weights.

\proofparagraph{Completing the activity bound.}
Combining witnesses into atomic sets and capping their weights can
only decrease total activity. The witness count, together with
\eqref{eq:5.13} and \eqref{eq:5.14}, gives
\begin{equation}\label{eq:5.15}
 \begin{aligned}
 \sum_pG_u(Q_p,\rho)
 &\le\sum_{z:\ u\in V_m(z)}
        \tau_m(z)C^{k_m-1}(3/5)^{k_mq_m}\\
 &<2q_mC^{k_m-1}16^{L_m}(3/5)^{k_mq_m}.
 \end{aligned}
\end{equation}
The factors account for window charges, choices of competitors,
and the requirement that all their tests pass. The decay from the
tests dominates the first two factors. Indeed,
\[
 k_mq_m=8L_m,\qquad
 C^{k_m-1}\le2^{4m(8m-1)}=2^{L_m-4m},\qquad
 16(3/5)^8<1/3.
\]
Substituting these bounds into \eqref{eq:5.15} gives
\[
 \begin{aligned}
 \sum_pG_u(Q_p,\rho)
 &<64m\,2^{L_m-4m}\bigl(16(3/5)^8\bigr)^{L_m}\\
 &<64m\,2^{-4m}(2/3)^{L_m}<1/5.
 \end{aligned}
\]
For the last inequality, $64m\,2^{-4m}\le1/2$ and
$(2/3)^{L_m}<1/4$ for every $m\ge2$.
The partial resampling theorem therefore avoids all bad events
using at most $|\mathcal H_m|/5$ expected steps. The update then
has the congestion and active-set guarantees proved at the start.
We describe how to sample the resampling sets in \cref{sec:5.3};
the expected polynomial cost of each step is proved in
Appendix~\ref{app:resampling-implementation}.
\end{proof}

\subsection{Combining the stages}\label{sec:5.2}

We can now iterate the one-stage lemma with successively smaller
periods. We must check that each stage meets the next stage's
congestion assumption and that the accumulated marks still satisfy
one local charge bound. Throughout, the input $F_0$ and scale
$c=D/16$ remain fixed.

\begin{proof}[Proof of \cref{thm:5.2}, apart from implementation]
\proofparagraph{Successive stages.}
Initially $\mathcal A$ contains every nonroot path of $F_0$.
If it is empty, choose arbitrary halves and no marks. Otherwise,
put $H=\max_{p\in F_0}|p|$. Dyadic sparsity gives initial
congestion at most $C_0=\lceil\log_2(H+1)\rceil$. Choose the
smallest power of two $M\ge2$ with $C_0\le2^{4M}$, and run the
stages with periods
\[
  M,M/2,\ldots,2.
\]
For powers of two $m\ge4$,
\begin{equation}\label{eq:5.16}
  8m+4+2\log_2m\le10m\le2^{2m}.
\end{equation}
Thus the output of period $m$ satisfies the congestion assumption
for period $m/2$. Conditional on the entire history of the completed
stages, the next class still consists of independent fair bits.
The one-stage lemma therefore applies at every step and preserves
the active-set invariant. At the final period $m=2$, each vertex
has at most $15$ unmarked paths that pass their tests and $7$
ineligible paths, giving congestion at most $22$.

\proofparagraph{Combined local charges.}
Let $B$ be the union of the marks from all stages. If stage $m$
marks $z$, assign it to $a(z)=a_m(z)$. A marked path leaves the
active set, so it is marked at most once. Fix a parent $u$.
A mark can be assigned to $u$ only in the stage whose depth class
contains $u$. Hence at most one inner sum below is nonzero:
\[
 b_c(u)=\sum_{m\text{ used}}\;
        \sum_{\substack{z\in B_m(X)\\a_m(z)=u}}P_u^c(z)\le1.
\]
In that stage, $P_u^c(z)=\tau_m(z)$, and the inequality follows
from avoiding $\mathcal B_u$. This proves \eqref{eq:5.3} for the
union of all marks. Charges assigned above $u$ may still pass
through $u$ from several stages; only the charges assigned to
$u$ come from one stage. This distinction is why we use the local
pruning lemma.

\proofparagraph{Final congestion and running time.}
Choose either balanced half for every bit not used by a stage.
By the active-set invariant, a path outside the final active set
is either marked or has an edge rejected by an already fixed bit.
Thus
\[
 \{z\in\Reach(X)\setminus B:|z|>0\}\subseteq\mathcal A_{\rm final}.
\]
The final active set has congestion at most $22$, so the same holds
for the unmarked reachable paths. The roots are distinct sources,
and no nonroot path ends at a source. This proves \eqref{eq:5.4}.

At period $m$, the expected number of resampling steps, conditional
on the earlier stages, is at most $|\mathcal H_m|/5$. Taking
expectations and summing over the disjoint depth classes bounds
the expected total by
\[
 \frac15\sum_{m\text{ used}}|\mathcal H_m|\le\frac{|F_0|}{5}.
\]
\end{proof}

\subsection{Implementation}\label{sec:5.3}
To complete the running-time proof, we must sample compatible atomic
sets with weights $Q_p$. Scanning the paths identifies the current
bad events, since windows, ranks, and charges are fixed within a
stage. For a violated event, the binomial counts above let us sample
a witness by first choosing its least-ranked path, then choosing
higher-ranked paths that pass their tests.

Different witnesses may give the same atomic set. For a fixed atomic
set, guessing its witness's least-ranked path fixes the common
endpoint; the atomic set identifies the participating trees, each
of which has at most one path to that endpoint. There are therefore
at most $|F_0|$ such witnesses, and they can be listed in polynomial
time. A rejection step corrects for these repetitions and for the
cap in $Q_p$. The calculation in
Appendix~\ref{app:resampling-implementation} shows that each repair has
uniformly bounded expected polynomial cost. Together with the
bound on the number of repairs, this completes \cref{thm:5.2}.

\subsection{Removing the remaining intersections}\label{sec:6.1}
We now account for the degree lost in \cref{cor:6.1}. Each of the
three losses occurs only once, regardless of the number of stages.

\begin{proof}[Proof of \cref{cor:6.1}]
\proofparagraph{Balanced selection.}
Reduce the working weights so that every nonterminal path has weighted
out-degree exactly $D$, as in \cref{sec:4.2}, and apply
\cref{thm:5.2} with $c=D/16$. The final child set at each parent
is one of its two original parts, regardless of how often its bit
was resampled. Every retained parent therefore has child weight at
least $(D-\delta)/2$ before pruning.

\proofparagraph{Pruning.}
Let $B$ be the union of all marks. At a path $u$, the inherited potential
counts the contributions of marks in its subtree that were charged
to ancestors above $u$:
\begin{equation}\label{eq:6.2}
  e_c(u)=\sum_{\substack{z\in B:\ u\preceq z\\a(z)\prec u}}P_u^c(z).
\end{equation}
The bound $b_c(u)\le1$ from \cref{thm:5.2} controls all marks assigned
to $u$. Apply \cref{lem:2.2} once to their union, within the selected
child sets, retaining the root-reachable paths with $e_c(u)<1$.
All marks are removed and all roots survive. Each retained parent loses less than
$2c=D/8$, so the remaining value is greater than
\[
  \underbrace{\frac{D-\delta}{2}}_{\text{selected half}}
  -\underbrace{\frac D8}_{\text{one pruning}}
  =\frac{3D}{8}-\frac\delta2.
\]
\proofparagraph{Assignment.}
Every retained path belongs to $\Reach(X)\setminus B$, so the
congestion is at most $22$. Give each nonroot occurrence a $1/22$
share of its graph vertex, assigned to its parent. The total share
of a vertex is at most one. By \cref{lem:2.4}, rounding these shares
and retaining the root-reachable paths gives vertex-disjoint trees
of value at least
\[
  \frac{3D/8-\delta/2}{22}-\delta
  =\frac{3D}{176}-\frac{45\delta}{44}.
\]
Restoring the original weights can only increase this value.
\end{proof}

\subsection{Completing arborescence configuration rounding}\label{sec:6.2}
The sparse-family result now completes configuration rounding:
apply sparse selection to the given configuration solution, then
apply \cref{cor:6.1} to the chosen trees. Recall that $\sigma=K/2^{13}$ and
$\varepsilon=\delta/\sigma$. The working degree is now $D=4\sigma$,
and the pruning scale used above is $c=D/16=\sigma/4$.

\begin{proof}[Proof of \cref{thm:tree-config-rounding}]
\proofparagraph{Degree guarantee.}
Assume $K/2^{17}-\delta>0$, or equivalently $\varepsilon<1/16$.
The sparse-selection guarantee therefore applies. By \cref{thm:4.2},
the supplied configuration solution yields a
dyadically sparse family with one source per block and exact working
degree $D=4\sigma$. Applying \cref{cor:6.1} gives
\begin{equation}\label{eq:6.3}
  \frac{3(4\sigma)}{176}-\frac{45\delta}{44}
  =\frac{12}{11}\left(\frac{K}{2^{17}}-\delta\right)
   +\frac{3\delta}{44}\ge\frac{K}{2^{17}}-\delta.
\end{equation}
Each step retains a rooted subtree of every chosen candidate, so
there is still one root per block.

\proofparagraph{Running time.}
Weighted star selection takes at most $r$ expected resampling steps.
For every resulting family $F_0$, congestion reduction takes at most
$|F_0|/5$ expected steps, each of expected polynomial cost by
Appendix~\ref{app:resampling-implementation}. These bounds are uniform in
$F_0$, so taking expectations gives the claimed total. Pruning and
assignment take deterministic polynomial time.
\end{proof}

\begin{remark}[Unit weights]\label{rem:integer-rounding}
For unit weights, $K\ge2^{17}d$ suffices to obtain degree at least
$d$, for every integer $d\ge1$. To see this, note that
$\sigma\ge16d$ and $6\sigma-1>0$, so the construction in
\cref{sec:unweighted-single-source} and LP duality give the
candidate distributions. Also,
$\varepsilon\le1/16$, so sparse selection applies, including when
$d=1$, and gives degree greater than $5\sigma-1\ge80d-1$.
Keep exactly $D=64d$ children at every nonterminal path. Balanced
selection keeps $32d$, and pruning with $c=D/16=4d$ removes fewer
than $8d$. Each retained parent therefore has at least $24d+1$
children, and congestion is at most $22$. Integral assignment
from \cref{lem:2.4} gives at least $d$ children per parent.
We do not need this stronger guarantee for the graph approximation
in \cref{cor:unweighted}.
\end{remark}

This completes the proof for MMDA and unweighted GMMDA. Indeed,
whenever the rounding bound is positive, the single-source
construction of \cref{sec:unweighted-single-source} supplies the
distributions required in \cref{sec:path-rounding-proof}, and
\cref{thm:tree-config-rounding} rounds them. For general weights
the same argument applies once we prove \cref{thm:3.1}.

\section{Single-source rounding with weights}\label{sec:3}
We return to the single-source problem. It remains to prove the
minimum-cost guarantee for general weights.

\begin{repeatedtheorem}{thm:3.1}{Minimum-cost single-source rounding, restated}
Let $x$ be a feasible degree-$K$ path-LP solution with path weights
at most $\delta$, and suppose $6K/2^{13}-\delta>0$.
For every prefix $p$ with $x_p>0$ and every nonnegative cost vector
$g$ on its strict extensions, a deterministic polynomial-time
algorithm returns a collision-free path tree $T_p$ rooted at $p$
such that
\[
 \val(T_p)>\frac{6K}{2^{13}}-\delta,
 \qquad
 \sum_{z\in T_p\setminus\{p\}}g(z)
 \le\frac1{x_p}\sum_{h\ge1}2^{-9h}
                 \sum_{z\in\Desc_h(p)}x_zg(z).
\]
\end{repeatedtheorem}

In \cref{sec:unweighted-single-source} we chose one child at a
time, blocking the vertices in its subtree before choosing the
next child. With weights, the number of available children alone
tells us little about their total weight. We instead choose the children
together, using pipage rounding to control their total weight.
This leaves us with a new difficulty. Having committed to the
children, how can we build a subtree below each of them without
using the same vertex twice?

We allow repetitions for now. When we build one child subtree,
we charge it for collisions with the others, including those we
have yet to construct. We then use \cref{lem:2.2} to remove all
repetitions in a single pruning step. Pruning anew at every level
of the recursion could accumulate degree losses.

\paragraph{Plan of the proof.}
Recall that $\sigma=K/2^{13}$. We keep the original path weights
throughout the proof.
\begin{enumerate}[leftmargin=*,itemsep=\smallskipamount]
\item \emph{Select the children.} Estimate the cost of each entire
child subtree and the collisions between pairs of subtrees. Start
with fractional child weight $8\sigma$ and round the selection
without increasing the combined cost, losing at most $\delta$ in degree.
\item \emph{Construct their subtrees.} Hold the other subtrees and
their estimates fixed. Collisions with them become additive path
costs, so the inductive guarantee replaces the next estimate by a
tree without increasing the combined cost.
\item \emph{Prune once.} The construction bounds the
collision cost at every prefix by one. These local bounds let us remove all repeated
vertices with degree loss less than $2\sigma$.
\end{enumerate}

\subsection{The tree before pruning}
\label{sec:weighted-recursive-costs}
Write $C_p$ for the tree constructed below $p$ before pruning. We
aim for degree at least $8\sigma-\delta$, leaving $2\sigma$ for
pruning. Each recursive call has two costs to control.

\paragraph{Inherited cost.}
A call at $p$ receives nonnegative path costs $g$. Its cost bound is
\[
 \Gamma_p(g)=\frac1{x_p}\sum_{h\ge1}\gamma^h
                  \sum_{z\in\Desc_h(p)}x_zg(z),
 \qquad\gamma=2^{-9}.
\]
As in \cref{sec:unit-direct-proof}, this estimates the cost of the
whole subtree below $p$, excluding $p$ itself: fractional costs are
normalized by $x_p$ and discounted by $\gamma$ at each level. The
recursive call must return a tree costing no more than this estimate.
The LP solution $x$ and the discount $\gamma$ remain fixed; only the
inherited costs change between calls.

\paragraph{Collision cost.}
To measure collisions in a path tree $C$, charge each pair
of paths ending at the same vertex to their longest common prefix,
written $\lcp(z,z')$. Recall the path product from
\eqref{eq:path-product}, with the fixed pruning scale $\sigma$:
\[
 P_u(z)=P_u^\sigma(z)
       =\prod_{u\prec q\preceq z}\frac{w_q}{\sigma}.
\]
The product is the contribution of a mark at $z$ to the pruning
potential at $u$. For a pair of paths ending at the same vertex,
removing either occurrence resolves that collision. We charge the
smaller of the two contributions, giving local collision cost
\[
 J_u(C)=\sum_{\substack{\{z,z'\}\subseteq C:\ \pathend(z)=\pathend(z')\\
                         \lcp(z,z')=u}}
              \min\{P_u(z),P_u(z')\}.
\]
Since graph paths are simple, two distinct paths with the same
endpoint cannot extend one another. Hence $J_u$ counts exactly the
collisions between different child subtrees of $u$. Collisions
within one child subtree are charged strictly below $u$ and will
be controlled by the corresponding recursive call.

To realize the smaller charges consistently across all occurrences
of a vertex, we designate as its representative an occurrence
maximizing the path product from the root of $C$. Cancelling the common prefix product shows
that every other occurrence contributes the minimum in its pair
with this representative. We verify this when choosing the marks
for pruning.

\begin{lemma}[Tree before pruning]\label{lem:weighted-candidate}
For every prefix $p$ with $x_p>0$ and nonnegative inherited costs $g$
on its strict extensions, we can construct a path tree $C_p$ rooted
at $p$ such that
\begin{equation}\label{eq:3.4}
 \begin{aligned}
 8\sigma-\delta\le\sum_{q\in\Ch_{C_p}(u)}w_q\le8\sigma
 &\qquad(u\in C_p\setminus\mathcal L),\\
 J_u(C_p)\le1
 &\qquad(u\in C_p\setminus\mathcal L),\\
 g(C_p\setminus\{p\})\le\Gamma_p(g).&
 \end{aligned}
\end{equation}
\end{lemma}
The degree bound leaves room for pruning. The inherited cost bound
lets a parent charge a child for collisions with other subtrees;
the bounds on $J_u$ then control the pruning loss at every retained
prefix. Thus the same recursive guarantee supports both construction
and pruning.

\subsection{Rounding at one prefix}
\label{sec:weighted-recursive-proof}

\begin{proof}[Proof of \cref{lem:weighted-candidate}]
We induct on the maximum length of an extension of $p$. If $p$ is
terminal, take $C_p=\{p\}$. Otherwise, assume the claim for every
child of $p$ and every nonnegative inherited cost function. We will
select children of total weight at least $8\sigma-\delta$ and
construct their subtrees so that both costs at $p$ satisfy the claim.

\proofparagraph{Subtree estimates and the initial selection.}
Before selecting a child $q$, we need an estimate for the cost of
its entire subtree. Use the same discounted masses as in $\Gamma_q$,
together with $q$ itself:
\[
 \pi_q(q)=1,\qquad
 \pi_q(z)=\gamma^{|z|-|q|}x_z/x_q\quad(z\succ q).
\]
We use $\pi_q$ only to estimate costs. We need no distribution over
trees with these marginals. For any nonnegative path costs $h$, the
estimate is
\[
 \langle\pi_q,h\rangle=h(q)+\Gamma_q(h).
\]
The inductive hypothesis supplies a tree below $q$ whose total
$h$-cost is at most $h(q)+\Gamma_q(h)$. We can therefore replace
$\pi_q$ by a tree without increasing the supplied $h$-cost.
We will use this replacement property with costs $h$ that include
both the inherited cost and collisions with the other child subtrees.

Use half of the discounted child mass for the initial selection:
\[
 f_q=\frac\gamma2\frac{x_q}{x_p}.
\]
Prefix monotonicity gives $0\le f_q\le\gamma/2<1$. The degree
constraint at $p$ gives
\[
 \sum_{q\in\Ch(p)}w_qf_q
 =\frac\gamma{2x_p}\sum_{q\in\Ch(p)}w_qx_q
 =\frac{\gamma K}{2}=8\sigma.
\]
Thus our choices of $\gamma$ and $\sigma$ give the required selected
weight. The factor $1/2$ also reserves room for collisions: as shown
below, the initial inherited cost is exactly $\Gamma_p(g)/2$.

\proofparagraph{Combining the two costs.}
When the selection of child $q$ has mass $y_q$, its subtree is
represented by $y_q\pi_q$. For distinct children $q,t$, define the
collision cost between their subtree estimates by
\[
 M_p(q,t)=\sum_{\substack{z\succeq q,\ z'\succeq t\\\pathend(z)=\pathend(z')}}
 \pi_q(z)\pi_t(z')\min\{P_p(z),P_p(z')\}.
\]
Each pair in this sum has longest common prefix $p$, so these are
exactly the pairs charged to $J_p$. The factor
$\pi_q(z)\pi_t(z')$ weights the two occurrences in the estimates.

As in \cref{sec:unit-direct-proof}, divide the inherited cost by
its allowed bound and add the collision cost. For child-selection
variables $y_q\in[0,1]$, set
\begin{equation}\label{eq:3.6}
 F(y)=\frac{\sum_q y_q\langle\pi_q,g\rangle}{\Gamma_p(g)}
       +\sum_{q<t}y_qy_tM_p(q,t),
\end{equation}
where $<$ is any fixed order on the children. If $\Gamma_p(g)=0$,
all descendant $g$-costs are zero; we omit the inherited-cost term
here and below. The first term is the estimated inherited cost as
a fraction of its allowed bound; the second is the estimated
collision cost at $p$. Both are nonnegative. It therefore suffices
to start with $F(f)<1$ and keep this bound while selecting children
and replacing their estimates by trees.

\proofparagraph{Bounding the initial cost.}
For a path $z$ at depth $h$ below $p$, let $q$ be its first child
after $p$. The definitions give
$f_q\pi_q(z)=\tfrac12\gamma^h x_z/x_p$.
Grouping descendants by this first child therefore gives
\[
 \begin{aligned}
 \sum_q f_q\langle\pi_q,g\rangle
 &=\frac1{2x_p}\sum_{h\ge1}\gamma^h
                      \sum_{z\in\Desc_h(p)}x_zg(z)\\
 &=\frac12\Gamma_p(g).
 \end{aligned}
\]
Thus the inherited-cost term is at most $1/2$.

\proofparagraph{Bounding the initial collisions.}
We compare the two paths in a collision at fixed depths $i,j\ge1$.
The key bound is
\begin{equation}\label{eq:3.5}
 \frac1{x_p^2}
 \sum_{\substack{z\in\Desc_i(p),\ z'\in\Desc_j(p)\\\pathend(z)=\pathend(z')}}
 x_zx_{z'}\min\{P_p(z),P_p(z')\}
 \le(K/\sigma)^{\min(i,j)}.
\end{equation}
Replace the minimum by $P_p(z)$ and sum first over $z'$.
For each fixed $z\in\Desc_i(p)$, conditional packing at
$(p,\pathend(z))$, restricted to $\Desc_j(p)$, bounds this inner
sum by $x_p$. Hence
\[
 \frac1{x_p^2}\sum_{z\in\Desc_i(p)}x_zP_p(z)
       \sum_{\substack{z'\in\Desc_j(p)\\\pathend(z')=\pathend(z)}}x_{z'}
 \le\frac1{x_p}\sum_{z\in\Desc_i(p)}x_zP_p(z)\le(K/\sigma)^i.
\]
The last step is the depth-mass bound~\eqref{eq:depth-mass-bound}
below $p$ at depth $i$, after dividing the product of the path
weights by $\sigma^i$. Interchanging the two paths gives
$(K/\sigma)^j$, proving the claim.
Taking the smaller of the two path products is what lets us use
the smaller of the two depth bounds. As in the two-depth estimate
of \cref{sec:unit-direct-proof}, the two occurrences need not have
the same depth.

Now expand the collision term using the coefficients
$f_q\pi_q(z)=\tfrac12\gamma^i x_z/x_p$ and apply \eqref{eq:3.5}:
\begin{equation}\label{eq:3.7}
 \sum_{q<t}f_qf_tM_p(q,t)
 \le\frac18\sum_{i,j\ge1}
                 \gamma^{i+j}(K/\sigma)^{\min(i,j)}.
\end{equation}
The factor $1/8$ includes $1/2$ for each of the two fractional
selections and $1/2$ to convert ordered pairs to unordered pairs;
including pairs below the same child only increases the sum.
Separate equal depths from unequal depths to obtain
\[
 \begin{aligned}
 \sum_{i,j\ge1}\gamma^{i+j}(K/\sigma)^{\min(i,j)}
 &=\sum_{m\ge1}(K\gamma^2/\sigma)^m
                     \left(1+2\sum_{r\ge1}\gamma^r\right)\\
 &=\frac{(K\gamma^2/\sigma)(1+\gamma)}
         {(1-K\gamma^2/\sigma)(1-\gamma)}.
 \end{aligned}
\]
Here $K\gamma^2/\sigma=1/32$ and $\gamma=2^{-9}$. Substituting these
values and the factor $1/8$ gives a collision term less than $1/100$.
Together, the two estimates give $F(f)<1/2+1/100<1$.
We next make the child selection integral while retaining this bound.

\proofparagraph{Rounding the choice of children.}
Keep the subtree estimates fixed, start with $y=f$, and use weighted pipage
rounding~\cite[Section~5]{AS04} to preserve the selected weight
without increasing $F$.
For two fractional coordinates, vary
\[
 y_j(t)=y_j+t/w_j,\qquad y_k(t)=y_k-t/w_k
\]
while both stay in $[0,1]$. The weighted sum remains $8\sigma$.
Along this interval, the coefficient of $t^2$ in $F$ is
$-M_p(j,k)/(w_jw_k)\le0$. Thus $F$ is concave in $t$, and one
endpoint does not increase it. Move to that endpoint, making at
least one coordinate integral, and repeat.

When at most one coordinate remains fractional, round it down.
This loses less than $\delta$ in weighted degree and cannot
increase $F$, since its coefficients are nonnegative. The selected
child set $A$ therefore satisfies
\begin{equation}\label{eq:3.8}
 8\sigma-\delta\le\sum_{q\in A}w_q\le8\sigma,
 \qquad F(\ind_A)<1.
\end{equation}
The child set is now fixed. It remains to replace each selected
child's estimate $\pi_q$ by an actual subtree.

\proofparagraph{Constructing the child subtrees.}
We construct the subtrees for $A$ one at a time, maintaining the
same two cost terms. Completed trees contribute actual occurrences;
the remaining children still contribute their estimates $\pi_q$.

For $t\in A$, let $\zeta_t$ be the incidence vector of its completed
tree, or $\pi_t$ if it has not yet been constructed. The combined
cost is then
\[
 \begin{aligned}
 \mathcal F(\zeta)
 ={}&\frac{\sum_{t\in A}\langle\zeta_t,g\rangle}{\Gamma_p(g)}\\
 &+\sum_{\substack{s,t\in A\\s<t}}
   \sum_{\substack{z\succeq s,\ z'\succeq t\\\pathend(z)=\pathend(z')}}
   \zeta_s(z)\zeta_t(z')\min\{P_p(z),P_p(z')\}.
 \end{aligned}
\]
Initially every $\zeta_t$ equals $\pi_t$, so
$\mathcal F(\zeta)=F(\ind_A)<1$. We maintain this bound through
each replacement.

Fix an unconstructed child $q$ and hold all other vectors
$\zeta_t$ fixed. A collision between $z\succeq q$ and another child
subtree now contributes a fixed charge whenever $z$ is used. Thus
all terms of $\mathcal F$ involving $\zeta_q$ are additive in the
paths below $q$. Their coefficient at $z$ is
\begin{equation}\label{eq:3.9}
 \widehat g_q(z)=\frac{g(z)}{\Gamma_p(g)}+
 \sum_{t\in A\setminus\{q\}}
 \sum_{\substack{z'\succeq t\\\pathend(z')=\pathend(z)}}
 \zeta_t(z')\min\{P_p(z),P_p(z')\}.
\end{equation}
This nonnegative cost accounts for the inherited objective and
collisions with every other child subtree. We pass it to $q$.
Collisions within $q$'s subtree are charged below $p$ and remain
the responsibility of the recursive call.

Apply the inductive hypothesis at $q$ with costs $\widehat g_q$.
It returns $C_q$ with
\[
 \widehat g_q(C_q)
 \le\widehat g_q(q)+\Gamma_q(\widehat g_q)
 =\langle\pi_q,\widehat g_q\rangle.
\]
The inductive hypothesis controls the cost strictly below $q$;
adding the fixed cost of $q$ gives the displayed bound. Each
cross-child pair with one path below $q$ appears exactly once in
$\mathcal F$, and all other terms stay fixed. Replacing $\pi_q$ by
the incidence vector of $C_q$ therefore changes $\mathcal F$ by
exactly
\[
 \widehat g_q(C_q)-\langle\pi_q,\widehat g_q\rangle\le0.
\]
The same call gives the required degree and local collision bounds
within $C_q$. Update the costs against the completed tree and repeat
for the next child. Every replacement preserves $\mathcal F<1$.

\proofparagraph{Verifying the bounds.}
Let $C_p$ be the union of $p$ and the selected child trees. All
vectors are now incidence vectors, so the combined cost is
\[
 \frac{g(C_p\setminus\{p\})}{\Gamma_p(g)}+J_p(C_p)<1.
\]
The two nonnegative terms give the inherited cost bound and
$J_p(C_p)<1$, with the same zero-cost convention as above.

The pipage step gives the degree bound at $p$. The inductive
hypothesis gives the degree and collision bounds strictly below it.
Every new collision created by joining the child trees has longest
common prefix $p$ and is counted in $J_p$. The collision bounds
within each child tree therefore remain valid, so $C_p$ satisfies
\eqref{eq:3.4}, completing the induction.
\end{proof}

\subsection{Removing repeated vertices}
The cost $J_u$ uses the smaller product in each colliding pair.
When a vertex occurs several times, we must make these comparisons
consistently. A single ordering of its occurrences, by their path
products from the root, will suffice.

\begin{proof}[Proof of \cref{thm:3.1}]
Apply \cref{lem:weighted-candidate} to construct $C_p$ with the given
costs $g$. For every vertex $v$ used by $C_p$, choose a representative
$o(v)$ maximizing $P_p(z)$ among
paths ending at $v$, with fixed tie-breaking. Mark every other
occurrence $z$ and assign it to
\[
 a(z)=\lcp\bigl(z,o(\pathend(z))\bigr).
\]
This is a proper ancestor of both paths. The representative's product
is at least $P_p(z)$. Factoring out their common prefix shows that
the same comparison holds at $a(z)$:
\[
 \begin{aligned}
 P_p(z)&=P_p(a(z))P_{a(z)}(z),\\
 P_p(o(\pathend(z)))&=P_p(a(z))P_{a(z)}(o(\pathend(z))).
 \end{aligned}
\]
Cancelling their common positive factor gives
$P_{a(z)}(z)\le P_{a(z)}(o(\pathend(z)))$. Thus the charge of the marked
occurrence is the smaller product in its collision pair. Distinct
marks determine distinct pairs, so at every prefix $u$,
\[
 b_\sigma(u)=\sum_{z:\,a(z)=u}P_u(z)\le J_u(C_p)\le1,
\]
since $P_u=P_u^\sigma$. Thus the representative choices give all
the local charge bounds needed for pruning.

Apply \cref{lem:2.2} with $c=\sigma$ and $A_u=1$. Every mark is
removed, the root survives, and every retained parent loses less
than $2\sigma$ in degree. Before pruning, its degree is at least
$8\sigma-\delta$ by \eqref{eq:3.4}.
The remaining tree is therefore collision-free and has value greater than
\[
 (8\sigma-\delta)-2\sigma=6\sigma-\delta.
\]
All costs are nonnegative, so pruning keeps the cost at most
$\Gamma_p(g)$. This proves the theorem. Each prefix is processed at
most once in the recursive construction. Its pair sums, pipage steps,
and final pruning take polynomial time in the encoding length of the
explicit path collection, weights, LP solution, and cost vector.
\end{proof}

By \cref{cor:3.2}, the cost guarantee now gives the required
distribution of trees for each source of positive mass, also for
general weights. Mixing these distributions within each block as in
\eqref{eq:tree-config-from-duality} and applying
\cref{thm:tree-config-rounding} completes the proof of
\cref{thm:main-rounding}.

\section*{Acknowledgments}
The author thanks L\'aszl\'o V\'egh and Siyue Liu for helpful discussions.

\appendix
\section{Implementing partial resampling}\label{app:resampling-implementation}
The main proof bounds the number of resampling steps. We now
implement the rule from \cref{sec:5.3}, showing how to sample each
repair in expected polynomial time without listing all witnesses.

The active paths, eligibility, windows, charges, and ranks stay fixed
while the bits in a stage are resampled. Given the current bits, scan
the windows and the ranked paths at each vertex to compute which
paths pass their tests, the counts $M_z$, and the bad-event sums.
These calculations take polynomial time.

Suppose $\mathcal B_p$ currently holds. We need to sample a
compatible atomic set $Y$ with probability proportional to $Q_p(Y)$.
We first sample a congestion witness, then correct for witnesses
that specify the same atomic set. The correction also accounts for
the cap in the definition of the hitting-set weights.

\proofparagraph{Proposing a witness.}
Before sampling, cap each witness weight at one. This leaves the
final capped weight $Q_p$ unchanged and gives an inverse-polynomial
lower bound on the acceptance probability, as we verify below.
Write $\bar\tau_z=\min\{1,\tau_m(z)\}$. First choose the
least-ranked path $z$ of a proposed witness with probability
proportional to
\[
  \bar\tau_z\binom{M_z}{k_m-1}
  \qquad(z:\ O_m(z)=1,\ a_m(z)=p),
\]
then choose uniformly $k_m-1$ of its higher-ranked competitors that
pass their tests. The probability of this second choice cancels the
binomial factor. Thus, if $Z_p$ is the sum of the displayed
weights, the proposed witness $T$ has probability
$\bar\tau_{z_*(T)}/Z_p$.

\proofparagraph{Finding witnesses for the same atomic set.}
Several witnesses may give the proposed atomic set $Y$. To find
them, enumerate eligible paths $z$ in $p$'s tree with $a_m(z)=p$.
For each such $z$, all members of the witness must end at the same
vertex as $z$. The sources of the parent paths indexed by $I(Y)$
identify the participating trees. Since each tree is collision-free,
it has at most one path to this vertex. Thus each choice of $z$ gives at most one
candidate witness. Check its eligibility, its least-ranked member,
and whether its atomic set is $Y$. This finds all witnesses giving
$Y$, of which there are at most $|F_0|$.

\proofparagraph{Obtaining the required distribution.}
Put
\[
  A_p(Y)=\sum_{\substack{T\text{ for }\mathcal B_p\\Y_T=Y}}\bar\tau_{z_*(T)}.
\]
Accept the proposed atomic set with probability
$\min\{1,A_p(Y)\}/A_p(Y)$; otherwise repeat the proposal step.
To check the resulting distribution, note that
\[
  \min\left\{1,\sum_T\min\{1,\theta_T\}\right\}
  =\min\left\{1,\sum_T\theta_T\right\}=Q_p(Y).
\]
The proposal probability of $Y$ is $A_p(Y)/Z_p$. Multiplying by
the acceptance probability gives $Q_p(Y)/Z_p$. Thus the accepted set
has probability proportional to $Q_p(Y)$, as required. Redraw its
variables independently from their original distributions.

\proofparagraph{Expected cost.}
Each witness contributes at most one to $A_p(Y)$, and there are
at most $|F_0|$ witnesses giving $Y$. Hence $A_p(Y)\le|F_0|$,
and every proposal is accepted with probability at least
$1/|F_0|$. We need at most $|F_0|$ proposals in expectation.
Generating each proposal and finding all witnesses for its atomic
set take polynomial time. Thus each repair has uniformly bounded
expected polynomial cost. Combining this with the bound on the
number of resampling steps proves the expected running time in
\cref{thm:5.2}.

\section{Proof of the height-reduction lemma}
\label{app:height-reduction}

\begin{proof}[Proof of \cref{lem:weighted-height}]
Let $T$ be the given arborescence, with at most $n$ vertices, value
$D>\delta$, and edge weights at most $\delta$.
Let $n_u$ be the size of the original subtree rooted at $u$.
To bound the height, delete every edge $u q$ with $n_q>n_u/2$,
and keep the root-reachable part. At most one child subtree can
contain more than half the vertices below its parent, so each parent loses weight at most
$\delta$. Its remaining degree is at least $D-\delta>0$, and no
new leaf is created. Along every retained edge, the original subtree
size decreases by a factor of at least two. The height is therefore
at most $\lceil\log_2 n\rceil$.
\end{proof}

\phantomsection
\addcontentsline{toc}{section}{References}
\bibliographystyle{alpha}
\bibliography{references}
\end{document}